\documentclass[preprints,review,accept,moreauthors]{Definitions/mdpi} 
\firstpage{1} 
\pubvolume{1}
\issuenum{1}
\articlenumber{0}
\pubyear{2026}
\copyrightyear{2026}
\datereceived{ } 
\daterevised{ } 
\dateaccepted{ } 
\datepublished{ } 
\newcommand{\E}{\mathbb{E}}
\newcommand{\Prob}{\mathbb{P}}
\newcommand{\KL}{D_{\mathrm{KL}}}
\newcommand{\hb}{h_{\mathrm b}}
\newcommand{\Hmin}{H_{\infty}}
\newcolumntype{Y}{>{\raggedright\arraybackslash}X}
\usepackage[colorinlistoftodos]{todonotes}

\Title{Entropy and Randomness of Financial Time Series:\\ Models, Tests, Applications}

\Author{Silvia Onofri \textsuperscript{1}\orcidA{}, Andrey Shternshis \textsuperscript{2,}*\orcidB{} and Stefano Marmi \textsuperscript{1}\orcidC{}}

\AuthorNames{Silvia Onofri, Andrey Shternshis and Stefano Marmi}

\address{%
\textsuperscript{1} \quad Scuola Normale Superiore, Piazza dei Cavalieri 7, 56126 Pisa, Italy\\
\textsuperscript{2} \quad Centre for Mathematical Sciences, Lund University, Box 118, 221 00, Lund, Sweden}

\corres{Correspondence: andrey.shternshis@math.lth.se}

\abstract{Entropy offers a quantitative way to study the uncertainty and temporal organization of financial time series. From the historical connection between information and capital growth, we introduce the principal entropy and complexity measures used in finance and examine what they reveal about price predictability, market efficiency and liquidity. Standard stochastic models illustrate how dependence, volatility and sampling affect the entropy of return signs. We then survey empirical evidence from daily to transaction-level data, with particular emphasis on microstructure and the emergence of randomness under temporal aggregation. Entropy-based statistical tests and methods developed for random-number generators provide complementary ways to detect regularities. Finally, we discuss the use of financial markets as sources of public randomness, where statistical uncertainty, the rate at which entropy is produced and resistance to adversarial manipulation become essential. The resulting perspective connects information theory, financial econometrics and cryptography through the study of randomness across time scales.}


\begin{document}


\section{Introduction}
The connection between information theory and financial time series is historical. Shannon's theory of communication introduced the notions of entropy, information and the entropy rate of a source \citep{Shannon}. Kelly's interpretation \citep{Kelly1956} of information rate made the link to capital growth explicit : Information about the outcome of a repeated gamble has a quantifiable value when wealth is allocated to maximize expected logarithmic growth. Thorp \citep{Thorp1969} developed this approach for favorable games and investment, while Cover and collaborators connected portfolio selection with prediction, universal coding and information \citep{AlgoetCover1988,BarronCover1988,Cover1991}. Cover's account of Shannon's interest in investment documents that this connection also belonged to Shannon's own research interests \citep{CoverShannon1998}. The use of entropy in finance therefore predates the more recent literature on market-complexity indicators.

This tradition contains two related questions: how valuable is information about future returns to an investor, and how much information about the future is already present in the observed market record? The first leads to growth-optimal investment; the second leads to statistical measures of predictability. The link can be made exact in simple betting models and provides a useful starting point for the study of market efficiency.

The efficient market hypothesis (EMH) holds that asset prices reflect the information available to market participants \citep{Fama,Samuelson1965,LeRoy1989}. In its weak form, the relevant information is the history of market prices and trading; the semi-strong form includes all publicly available information, and the strong form also includes private information. In empirical work, the weak form motivates tests of whether the history of prices can improve forecasts and, ultimately, support risk-adjusted excess returns. Predictable volatility, bid--ask reversals and order-flow persistence are important features of financial data. Information-theoretic measures help identify such regularities and quantify the uncertainty that remains after accounting for them.

An extensive empirical literature uses entropy or compressibility operationally as a \emph{measure of informational efficiency}. Shmilovici and coauthors test the compressibility of return sequences, while Risso ranks markets and relates local symbolic entropy to financial crashes \citep{Shmilovici2003,Risso2008,Risso1}. Ordinal, approximate-entropy and multiscale approaches develop related comparisons \citep{Zunino2009,Oh2007,Alvarez2012}. Against this background, the use of random-number-generator diagnostics by Doyle and Chen, and later Moews, is a natural extension: patterns inconsistent with a random benchmark can be sought using a collection of tests rather than a single scalar summary \citep{doyle2013patterns,moews2024random}. 

Much of this literature uses daily stock indices, exchange rates or commodity prices. Intraday and transaction-level records offer more observations but expose the observation mechanism: an unchanged transaction price is not necessarily an unchanged latent value, and trades do not advance at a constant rate in calendar time \citep{Cont,Engle00,hasbrouck2007}. High-frequency entropy is consequently a distinct inferential problem, not simply a more precise version of daily entropy. Explicit stochastic-model benchmarks help connect these resolutions: linear dependence, volatility clustering, mean reversion and price observation noise affect signs in different ways.

Earlier reviews of entropy in finance have emphasized portfolio selection, asset pricing and risk management \citep{Zhou2013}. Zanin et al.\ \citep{Zanin2012} survey permutation entropy and its applications, including econophysics; Olbr\'{y}s \citep{Olbrys2026} organizes symbolic time series methods used in finance. Our emphasis is the relationship between entropy and randomness of financial records, from models for the signs of returns to empirical predictability at different frequencies and the potential use of market data as a public entropy source. We adopt a selective narrative approach, drawing on foundational and recent contributions. 

Section~\ref{sec:foundations} introduces the financial and information-theoretic concepts. Section~\ref{sec:families} surveys entropy measures; Section~\ref{sec:models} collects benchmarks for binary sign sequences. Section~\ref{sec:daily} reviews empirical predictability from daily to transaction-level data. Section~\ref{sec:tests} discusses statistical tests and random-number-generator diagnostics, and Section~\ref{sec:aggregation} examines temporal aggregation. Section~\ref{sec:beacons} turns to public randomness beacons, followed by the conclusions.

\section{Entropy, Information and Market Efficiency}
\label{sec:foundations}
\subsection{Marginal uncertainty, temporal dependence and predictability}
Let $P_t>0$ denote an observed price and $r_t=\ln(P_t/P_{t-1})$ its log return. A coding rule $Q$ maps each return to a symbol $S_t=Q(r_t)$ in a finite alphabet $\mathcal A$ of size $a$. For example, the sign of a nonzero return can be represented by a bit. Unless otherwise stated, information quantities use base-two logarithms and are measured in bits. For a stationary symbolic process (its joint laws are invariant under shifts of time), write $p(w)$ for the probability of a word $w$ of length $m$ and define
\begin{align}
H_m&=-\sum_{w\in\mathcal A^m}p(w)\log_2p(w),\qquad 0\log_2 0=0,\label{eq:block}\\
h&=\lim_{m\to\infty}\frac{H_m}{m}
 =\lim_{m\to\infty}(H_m-H_{m-1}),\qquad H_0=0.\label{eq:rate}
\end{align}
The marginal entropy $H_1$ describes uncertainty in one symbol. The entropy rate $h$ describes the uncertainty remaining per symbol after conditioning on an indefinitely long past. The chain rule gives $H_m-H_{m-1}=H(S_t\mid S_{t-m+1}^{t-1})$, where $S_i^j$ denotes the block from $i$ to $j$. By stationarity and the fact that conditioning on additional observations cannot increase conditional entropy, these differences decrease to a nonnegative limit. Their Ces\`aro averages are $H_m/m$, giving the same limit and the inequalities
\begin{equation}
0\le h\le H_m-H_{m-1}\le H_1\le\log_2 a.
\label{eq:hierarchy}
\end{equation}
For discrete variables $X,Y$, the conditional entropy $H(X\mid Y)$ is the average, over $Y$, of the entropy of the conditional law of $X$. Their mutual information is $I(X;Y)=H(X)-H(X\mid Y)$: it measures the reduction in uncertainty about $X$ obtained by observing $Y$. Thus $I(S_t;S_{t-m+1}^{t-1})=H_1-(H_m-H_{m-1})$, and $H_1-h$ is the information about the next symbol carried by its entire past.

Marginal entropy and entropy rate can be very different. A stationary alternating binary sequence with a randomly chosen initial phase has $H_1=1$ but $h=0$: its histogram is uniform and its future is completely determined after one observation. An independent Bernoulli sequence with success probability $p\ne1/2$ has $h=H_1=\hb(p)<1$, where $\hb(p)=-p\log_2p-(1-p)\log_2(1-p)$. Its entropy deficit relative to a fair coin is marginal imbalance, not memory. For a stationary binary process,
\begin{equation}
1-h=\underbrace{1-H_1}_{\text{marginal imbalance}}+
\underbrace{H_1-h}_{\text{temporal information}}.
\label{eq:decomposition}
\end{equation}
Reporting these components separately avoids interpreting every excess of upward returns as dependence on past returns.

Entropy also has a forecasting interpretation. Let $\mathcal F_{t-1}$ denote the information available before time $t$ (formally, a sigma-algebra; the increasing family $(\mathcal F_t)$ is a filtration). If $p(\cdot\mid\mathcal F_{t-1})$ is the true conditional law and $q(\cdot\mid\mathcal F_{t-1})$ a probabilistic forecast, the expected logarithmic loss $\E[-\log_2 q(S_t\mid\mathcal F_{t-1})]$ equals $H(S_t\mid\mathcal F_{t-1})$ plus the expected Kullback--Leibler (KL) divergence. For two laws $p,q$ on the same alphabet, $\KL(p\Vert q)=\sum_s p(s)\log_2[p(s)/q(s)]$ is nonnegative, vanishing exactly when the laws agree (and infinite if $q$ assigns zero probability to an event of positive $p$ probability) \citep{Kullback,cover2006elements}. A forecast based on the past can therefore improve probability estimates even when the most likely direction of the next price change remains the same.
\subsection{From information to capital growth}
An elementary betting model makes the connection between information and capital growth. Let $X$ denote the outcome of a bet with $a$ possible outcomes and probabilities $p_i=\Prob(X=i)$. Allocate fractions $b_i\ge0$ of wealth to the outcomes, with $\sum_i b_i=1$. If outcome $i$ occurs, the fraction $b_i$ pays a gross factor $a$ and all other stakes are lost. The expected logarithmic growth of wealth, measured in bits per bet, is
\begin{equation}
g(b)=\sum_i p_i\log_2(ab_i)
=\log_2a-H(p)-\KL(p\Vert b).
\label{eq:kelly}
\end{equation}
Nonnegativity of KL divergence proves that $b_i=p_i$ maximizes growth and gives $g^*=\log_2a-H(X)$. If a signal $Y$ is observed before placing the bet, the investor can instead choose $b_i(Y)=\Prob(X=i\mid Y)$. Conditional on $Y=y$, the same argument gives the optimal growth $\log_2a-H(X\mid Y=y)$, so averaging over signals gives $g_Y^*=\log_2a-H(X\mid Y)$. Subtraction yields $g_Y^*-g^*=I(X;Y)$. For repeated bets generated by a stationary sequence, optimal expected growth per period using the entire past is $\log_2a-h$. This is the information--growth relationship underlying Kelly's criterion \citep{Kelly1956,cover2006elements}.

In this model the payoff is fixed in advance and the investor may allocate wealth to every outcome. Stocks instead have variable return magnitudes and trading constraints. Barron and Cover \citep{BarronCover1988} bound the additional optimized logarithmic growth obtained from side information by the mutual information between that information and the return vector. Algoet and Cover \citep{AlgoetCover1988} extend log-optimal investment to stationary dependent markets. Cover's universal portfolio \citep{Cover1991} spreads initial wealth across constant rebalanced portfolios (each maintains fixed proportions in the assets at every period); as wealth accumulates, the better-performing portfolios receive greater weight. Under its frictionless-market assumptions, its asymptotic growth rate matches the best such portfolio chosen in hindsight. These results explain how information can be valued in terms of capital growth, while the value of a particular financial prediction depends on the available payoffs and trading costs.

\subsection{Market efficiency and statistical independence}
A common statistical formulation of weak-form efficiency tests a martingale-difference condition on returns. It concerns a conditional mean, for example $\E[R_t\mid\mathcal F_{t-1}]=0$ for an appropriately specified excess return $R_t$ \citep{Fama, Campbell1998econometrics}. It does not impose independent observations, Gaussianity, constant variance or equally probable signs. Moreover, the martingale property of a discounted price under an equivalent pricing measure is not a claim that physical-measure log returns are independent or have zero mean \citep{LeRoy1989}. Expected returns, risk compensation and the admissible information set must be specified before an economic efficiency hypothesis is tested. Two examples expose this gap. If $R_t=\sigma_t\varepsilon_t$, with positive predictable $\sigma_t$ and innovations that are conditionally symmetric with mean zero, $R_t$ can be a martingale difference despite predictable magnitudes. Alternatively, independent increments equal to $+1$ with probability $0.9$ and $-9$ with probability $0.1$ have zero conditional mean but very unbalanced signs. A fair-coin test rejects the latter even though past observations contain no incremental information. At high frequency, transaction costs and execution constraints add further separation between statistical predictability and economic exploitability.

The adaptive markets perspective makes changing degrees of predictability plausible \citep{Lo04}; computational approaches make the resources of the predictor explicit \citep{hasanhodzic2011computational,brandouy2014computational}. To quantify departures from randomness, one specifies a \emph{null hypothesis}: a probability model for the observations under which the distribution of a test statistic can be calculated or simulated. A fair-coin null tests both independence and balance of binary signs; a null of independent signs with an unknown probability of an increase tests temporal dependence separately.

\section{Entropy and Complexity Measures for Market Data}
\label{sec:families}
Financial applications can be organized by the representation of observations and by the kind of uncertainty being measured: recurrence of symbolic words, ordinal or amplitude patterns, distributions and information shared between streams.
\subsection{Symbolic representations: words, compression and ordinal patterns}
A symbolic encoding selects the information retained from each observation. Signs retain direction and discard magnitude; fixed thresholds retain coarse information about return size. A ternary encoding can distinguish negative, near-zero and positive returns, or divide a distribution into three equal-probability regions. Quantile coding makes marginal frequencies approximately uniform by construction; meaningful temporal information then resides in multi-symbol words. Thresholds estimated from a complete future-containing window are suitable for some retrospective descriptions, but introduce look-ahead if interpreted as a real-time forecasting procedure.

Early financial applications examine local order and conditional entropy \citep{Molgedey2000,London2001}. Compression offers another route to temporal organization. Lempel--Ziv parsing measures the novelty of substrings \citep{LempelZiv1976}; suitably defined match-length estimators converge to entropy rates under explicit source assumptions \citep{Kontoyiannis1998}. Financial studies use stochastic complexity, universal compression and algorithmic-complexity proxies to compare markets and intraday foreign exchange \citep{Shmilovici2003,Giglio2008,Shmilovici2009}. Adaptive coding can capture recurring words of different lengths, whereas fixed-block estimates use a prescribed memory length. Compression ratios depend on the encoding and compressor; they are practical proxies for algorithmic complexity.

\paragraph{Ordinal patterns and statistical complexity}
Permutation entropy replaces amplitudes by ordinal patterns of an embedding $(r_t,r_{t+\tau},\ldots,r_{t+(d-1)\tau})$ \citep{BandtPompe2002}; a broad methodological survey is provided by Zanin et al.\ \citep{Zanin2012}. For independent identically distributed continuous observations the $d!$ permutations are equiprobable, giving maximum entropy $\log_2(d!)$. The normalized statistic is
\begin{equation}
H_{\mathrm{PE}}(d,\tau)=\frac{-\sum_{\pi}p(\pi)\log_2p(\pi)}{\log_2(d!)}.
\end{equation}
Its invariance to strictly increasing transformations is useful across differently scaled assets. 

The complexity--entropy plane combines entropy with a measure of distance from the uniform distribution, often based on Jensen--Shannon divergence \citep{Rosso2007}. It distinguishes some processes with similar entropy but different distributions of ordinal patterns. Zunino et al.\ \citep{Zunino2009,Zunino2010} use it, together with missing patterns, to compare developed and emerging stock markets. The resulting scores describe both the diversity and the distribution of observed ordinal configurations.

\subsection{Amplitude-pattern and multiscale measures}
Approximate entropy (ApEn) measures the regularity of short amplitude patterns \citep{Pincus1991}. Given a series $x_1,\ldots,x_N$, let $C_i^m(r)$ be the fraction of length-$m$ vectors whose maximum coordinatewise distance from $(x_i,\ldots,x_{i+m-1})$ is at most $r$. ApEn is the difference of the mean log match fractions at lengths $m$ and $m+1$. Sample entropy (SampEn) instead takes the negative logarithm of the ratio of matching-pair frequencies at those lengths, excluding comparisons of a vector with itself \citep{Richman2000}. Both quantify the persistence of similarity when a pattern is extended by one observation. Pincus and Kalman \citep{PincusKalman2004} distinguish serial irregularity from volatility; Oh et al.\ \citep{Oh2007} apply ApEn to foreign-exchange efficiency. The pattern length $m$, tolerance $r$ and the number of available matches govern the resolution of these measures.

Multiscale entropy applies an entropy statistic, often SampEn, to a family of coarse-grained records \citep{Costa2002}. For example, one can average consecutive groups of returns and measure irregularity in the resulting sequences, as the group length increases. The method reveals changes of organization across time scales \citep{Alvarez2012}; both the distribution of the coarse-grained observations and their number change with scale.

Spectral or singular-value entropy summarizes the distribution of power or singular values rather than the full sequence law; financial applications include an SVD-based efficiency test \citep{Alvarez21}. Cluster entropy provides a different description through distributions of cluster durations and correlations \citep{Carbone22}. 

\subsection{Generalized entropy and multivariate dependence}
R\'enyi entropy \cite{Renyi1961measures}, $H_q=(1-q)^{-1}\log_2\sum_i p_i^q$, changes the weighting of common and rare events; its $q\to\infty$ limit is min-entropy $-\log_2\max_i p_i$, which measures the uncertainty associated with the most likely outcome. Tsallis entropy, $S_q=(1-\sum_i p_i^q)/(q-1)$, provides a related nonadditive family \citep{Tsallis1988}. Varying $q$ emphasizes different parts of a probability distribution, including rare or frequent events.

For two streams, transfer entropy is conditional mutual information,
\begin{equation}
T_{X\to Y}=I\!\left(Y_t;X_{t-k}^{t-1}\mid Y_{t-\ell}^{t-1}\right).
\label{eq:te}
\end{equation}
It quantifies incremental predictive information beyond the target's own past \citep{Schreiber2000}. Applications study information exchange between financial series and price discovery across markets \citep{Marschinski2002,Dimpfl2013}. For Gaussian variables it is equivalent, up to the conventional scale factor, to a Granger-causality measure \citep{Barnett2009}. Nonlinear dependence can make the information-theoretic extension valuable. In financial applications, the interpretation of directed information depends on the alignment of the two series and on the information included in the conditioning set.

\subsection{Distributional entropy, risk and maximum-entropy inference}
For a continuous variable $X$ with probability density $f(x)$, differential entropy is defined (when the integral exists) by
\begin{equation*}h_{\mathrm{diff}}(X)=-\int f(x)\log_2 f(x)\,dx.\end{equation*} It describes the spread of a distribution and changes with units: $h_{\mathrm{diff}}(cX)=h_{\mathrm{diff}}(X)+\log_2|c|$ for $c\ne0$. Thus distributional entropy and entropy of a temporal process capture different properties. In finance, the former has been studied as a measure of uncertainty and in relation to portfolio risk \citep{Dionisio,Zhou2013}.

Maximum-entropy inference selects a probability distribution under given constraints. Following Jaynes \citep{Jaynes1957}, maximizing differential entropy subject to a fixed mean potential $\int V(x)f(x)\,dx$ - or equivalently minimizing Helmholtz free energy - yields the stationary Gibbs–Boltzmann density $f(x)=Z^{-1}\exp[-\beta V(x)]$, where $Z=\int\exp[-\beta V(x)]\,dx$ 
is the partition function and $\beta$ is the Lagrange multiplier fixed by the constraint \cite{dragulescu2000statistical}. Building on Langevin and effective-potential models of financial dynamics \cite{bouchaud1998langevin,watanabe2009random}, Kim and Marmi  \citep{KimMarmi2015} apply this framework to deviations of market valuations from a fundamental reference level using historical cyclically adjusted price-to-earnings (CAPE) ratios. The shapes of their inferred effective potentials distinguish mean-reverting (strongly confining) from trend-following (flat or weakly confining) market regimes. In this formulation, entropy characterizes the stationary distribution of valuation deviations rather than temporal predictability.


Table~\ref{tab:methods} summarizes the entropy and complexity measures introduced in this section and the questions they address.

\begin{table}[t]
\caption{Entropy and complexity measures for financial time series.}
\label{tab:methods}
\small\renewcommand{\arraystretch}{1.12}
\begin{tabularx}{\linewidth}{@{}>{\raggedright\arraybackslash}p{2.8cm}YY@{}}\toprule
Measure & Primary question & Main parameters / features \\\midrule
Marginal Shannon / differential entropy & How dispersed is the one-observation distribution? & Distribution, bins or units.\\
Block entropy / entropy rate & How much uncertainty remains after past symbols? & Alphabet, memory horizon and stationarity.\\
Permutation entropy & How diverse are ordinal patterns? & Ties, embedding size and level-versus-return benchmarks matter.\\
ApEn / SampEn / multiscale entropy & How often do similar trajectories remain similar? & Tolerance, embedding and shrinking scale-specific samples matter.\\
Compression / match lengths & How much recurrent structure can be encoded? & Asymptotic entropy interpretation is estimator- and source-specific.\\
Transfer entropy & Does another stream improve conditional prediction? & Conditioning variables and lag lengths.\\
Conditional min-entropy & How well can an informed adversary guess the source? & Source distribution and available side information.\\\bottomrule
\end{tabularx}
\end{table}

\section{Sign Entropy in Standard Stochastic Models}
\label{sec:models}
The models used in quantitative finance provide controlled benchmarks for interpreting an entropy deficit. The relevant object from Table \ref{tab:methods} for estimating deficit is the \emph{discrete} entropy of a sampled sign process. We summarize results and elementary calculations from standard model definitions \citep{BrockwellDavis2016,Engle1982,Bollerslev1986,BlackScholes1973,UhlenbeckOrnstein1930}, and from the sign-entropy literature \citep{Calcagnile,BroutyGarcin2024}. The conditioning inequalities and the examples below are elementary deductions from these models, included for exposition. Exact rates and finite-memory bounds are distinguished throughout.

\subsection{Conditioning and Gaussian linear models}
Let $X_t$ be stationary, with $\Prob(X_t=0)=0$, and put $B_t=\mathbf1\{X_t>0\}$. Write $\mathcal G_{t-1}=\sigma(B_{t-1},B_{t-2},\ldots)$ for the sign history and $\mathcal F_{t-1}\supseteq\mathcal G_{t-1}$ for a richer past information set. If $p_t=\Prob(X_t>0\mid\mathcal F_{t-1})$, then
\begin{equation}
\E\hb(p_t)\ \le\ h_B
=\E\hb\!\left(\E[p_t\mid\mathcal G_{t-1}]\right)
\ \le\ \hb\!\left(\Prob(X_t>0)\right).
\label{eq:signconditioning}
\end{equation}
\emph{Proof.} The tower property gives the success probability conditional on the sign past; conditional entropy is its expected binary entropy. Concavity of $\hb$ gives both inequalities. Consequently, knowing the past amplitudes or volatility state can reduce uncertainty more than knowing past signs. Substituting a full-state transition probability into $\hb$ and averaging generally gives a lower bound, not the sign entropy rate.

\paragraph{Gaussian AR, MA and ARMA processes.}
For a centered stationary Gaussian process with unit variance and correlation $\rho(k)$, its sign law is determined by Gaussian orthant probabilities. If $R_m=(\rho(i-j))_{i,j=1}^m$, $s\in\{-1,1\}^m$ and $D_s=\operatorname{diag}(s)$, then
\begin{equation}
p_m(s)=\int_{(0,\infty)^m}\varphi_m(z;D_sR_mD_s)\,dz,
\qquad \eta_m:=H_m-H_{m-1}\downarrow h_B.
\label{eq:orthants}
\end{equation}
Here $\varphi_m(\cdot;R)$ is the centered Gaussian density with covariance $R$, assumed nonsingular. These integrals provide a systematic route to finite-block entropies; they do not usually reduce to a closed formula for the limiting rate.

The bivariate case uses the Gaussian arcsine identity \citep{vanvleck1966spectrum}, also relevant to the analysis of AR and MA sign entropy in \citet{Calcagnile}:
\begin{equation}
\begin{split}
q(k):=\E[(2B_t-1)(2B_{t-k}-1)]
=\frac{2}{\pi}\arcsin\rho(k),\qquad\\
h_B\le\eta_2=f(\rho(1)),\quad
f(x):=\hb\!\left(\frac12+\frac{\arcsin x}{\pi}\right).
\end{split}
\label{eq:gaussiansigns}
\end{equation}
By rotational symmetry of two independent standard normals, the probability of equal signs is $1/2+\arcsin(\rho)/\pi$. In particular, $1-f(\rho)=2\rho^2/(\pi^2\ln2)+O(\rho^4)$ near zero.

For a causal Gaussian ARMA$(p,q)$ process,
\begin{equation}
X_t-\sum_{i=1}^{p}\phi_iX_{t-i}
=\varepsilon_t+\sum_{j=1}^{q}\theta_j\varepsilon_{t-j},
\qquad
\rho(k)=\frac{\sum_{j\ge0}\psi_j\psi_{j+k}}{\sum_{j\ge0}\psi_j^2},
\label{eq:armasigns}
\end{equation}
where $X_t=\sum_{j\ge0}\psi_j\varepsilon_{t-j}$ and the innovations are independent centered Gaussians. Assume that the autoregressive polynomial has all its zeros outside the closed unit disk, giving the causal stationary solution \citep{BrockwellDavis2016}. AR$(1)$ gives $\rho(k)=\phi^{|k|}$ for $|\phi|<1$; MA$(1)$ gives $\rho(1)=\theta/(1+\theta^2)$ and zero correlations at higher lags. For ARMA$(1,1)$,
\begin{equation}
\rho(1)=\frac{(\phi+\theta)(1+\phi\theta)}{1+2\phi\theta+\theta^2},
\qquad \rho(k)=\phi^{k-1}\rho(1),\quad k\ge1.
\label{eq:arma11}
\end{equation}
These formulas, together with Equation~\eqref{eq:orthants}, specify the sign-entropy problem. Gaussianity is essential to recovering orthant probabilities from covariances; for non-Gaussian ARMA innovations, the same autocorrelation need not imply the same sign entropy. Although an AR$(1)$ process is Markov, its signs generally are not: the sign correlations at lags one and two, given by Equation~\eqref{eq:gaussiansigns}, do not generally satisfy the binary Markov identity $q(2)=q(1)^2$. Conditioning on the full previous value $X_{t-1}$ gives the lower bound
\begin{equation}
L(\phi):=\int_{\mathbb R}\varphi(z)
\hb\!\left[\Phi\!\left(\frac{\phi z}{\sqrt{1-\phi^2}}\right)\right]dz
\ \le\ h_B\le\eta_m\le f(\phi),\quad m\ge2,
\label{eq:arlower}
\end{equation}
where $\varphi,\Phi$ are the standard normal density and distribution function.

Short covariance memory is also different from short conditional memory. Gaussian MA$(1)$ signs are independent at lags greater than one, but they need not form a first-order Markov chain. Conversely, the AR$(2)$ model $X_t=\phi X_{t-2}+\varepsilon_t$ has $\rho(1)=0$ and $\rho(2)=\phi$. Hence $\eta_2=1$, while $h_B\le H(B_t\mid B_{t-2})=f(\phi)<1$ for $\phi\ne0$. This simple example explains why an adjacent-pair statistic can miss structure that longer words or a battery of tests detect.

For Figure~\ref{fig:models}, a sharper AR$(1)$ upper bound is computed without simulation. Central symmetry makes the third sign moment zero, so
\begin{equation}
p_3(s_1,s_2,s_3)=\frac18\left[1+q(1)(s_1s_2+s_2s_3)+q(2)s_1s_3\right].
\label{eq:threeorthant}
\end{equation}
Summing $-p_3\log_2p_3$ gives $H_3$, and $\eta_3=H_3-H_2$ is an exact finite-memory quantity, still an upper bound on $h_B$.

\subsection{Volatility dynamics and independent-increment benchmarks}
Consider a causal return process $X_t=\sigma_t\varepsilon_t$, where $\sigma_t>0$ is measurable with respect to the past and the continuous innovations are independent and identically distributed, independent of that past. This includes zero-location ARCH and GARCH models \citep{Engle1982,Bollerslev1986}; for example,
\begin{equation}
\sigma_t^2=\omega+\alpha X_{t-1}^2+\beta\sigma_{t-1}^2,
\qquad \omega>0,\quad\alpha,\beta\ge0.
\end{equation}
Assume a well-defined stationary solution; $\alpha+\beta<1$ with unit-variance innovations is a familiar sufficient finite-variance condition. Then
\begin{equation}
B_t=\mathbf1\{\varepsilon_t>0\}\quad\text{pathwise},\qquad
H_m=m\hb(p),\quad h_B=\hb(p),\quad p=\Prob(\varepsilon_t>0).
\label{eq:garchsign}
\end{equation}
Positive scaling preserves signs, and the innovation signs are independent. Symmetric innovations give exactly one bit per observation, regardless of volatility persistence. Gaussianity is unnecessary; symmetric Student innovations give the same sign result. A zero innovation mean alone does not imply $p=1/2$.

Asymmetric volatility feedback, as in EGARCH \citep{Nelson1991}, does not invalidate this argument if volatility remains a positive predictable scale multiplying independent innovations and the conditional location is zero. Past signs may forecast future \emph{magnitudes} while future signs remain independent. The argument changes when $X_t=\mu_t+\sigma_t\varepsilon_t$. For Gaussian innovations,
\begin{equation}
\Prob(X_t>0\mid\mathcal F_{t-1})=\Phi(\mu_t/\sigma_t).
\label{eq:driftsign}
\end{equation}
Even a constant nonzero $\mu_t=\mu$ can therefore produce time-varying full-information sign probabilities through volatility. Christoffersen and Diebold \citep{ChristoffersenDiebold2006} analyze precisely this relation between volatility dynamics, directional forecasting and return horizon. Whether the information survives conditioning on past \emph{signs only} is governed by Equation~\eqref{eq:signconditioning}. In ARMA--GARCH models, sign entropy should consequently distinguish raw returns from innovations after conditional-location removal; dividing raw returns by positive fitted volatility alone leaves their signs unchanged.

\paragraph{Brownian motion and the Black--Scholes benchmark.}
For arithmetic Brownian motion $dX_t=b\,dt+\sigma\,dW_t$, disjoint increments of length $\Delta$ are independent normal variables with mean $b\Delta$ and variance $\sigma^2\Delta$. Their signs are therefore independent with entropy rate $\hb[\Phi(b\sqrt\Delta/\sigma)]$. In the geometric Brownian motion underlying Black--Scholes \citep{BlackScholes1973}, $dP_t/P_t=\mu\,dt+\sigma\,dW_t$, the corresponding result is
\begin{equation}
r_n=\log\frac{P_{n\Delta}}{P_{(n-1)\Delta}}
\overset{\mathrm{iid}}{\sim}N\!\left((\mu-\sigma^2/2)\Delta,\sigma^2\Delta\right),
\qquad h_B=\hb\!\left[\Phi\!\left(\frac{(\mu-\sigma^2/2)\sqrt\Delta}{\sigma}\right)\right].
\label{eq:bsentropy}
\end{equation}
The signs of price changes and log returns agree. Centering log returns gives fair independent signs; uncentered signs need not be fair, even though they have no temporal information. Under a risk-neutral measure the drift parameter changes, but the fair-sign conclusion still does not follow automatically.

\paragraph{Stochastic volatility.}
The independent-sign result extends to a useful continuous-time benchmark. For $dX_t=\sqrt{V_t}\,dW_t$ with zero drift, assume the entire positive volatility process is independent of $W$. Conditional on its path, disjoint increments are independent centered Gaussians, each with a fair sign; their joint sign probabilities are $2^{-m}$ and remain so after averaging over volatility. The sign entropy rate is therefore one bit. This argument does not apply to leverage models with correlated price and volatility drivers, such as Heston's model \citep{Heston1993}, or to log returns with an integrated It\^o drift. A finite-interval stochastic integral cannot generally be replaced by a Gaussian with variance frozen at the interval's beginning.

\subsection{Mean reversion and persistence across scales}
Let $dX_t=-\kappa(X_t-m)\,dt+\sigma\,dW_t$, with $\kappa>0$, start in its stationary distribution. The Ornstein--Uhlenbeck model \citep{UhlenbeckOrnstein1930}, used for mean-reverting quantities and in Vasicek's short-rate model \citep{Vasicek1977}, has covariance $\gamma(t)=v\exp(-\kappa|t|)$, with $v=\sigma^2/(2\kappa)$. At a regular mesh $\Delta$, the centered \emph{levels} $Z_n=X_{n\Delta}-m$ are Gaussian AR$(1)$ with coefficient $a=\exp(-\kappa\Delta)$. Their sign entropies are therefore bounded by Equation~\eqref{eq:arlower}; the adjacent-sign entropy is $f(a)$.

\begin{figure}[t]
\centering
\includegraphics[width=\linewidth]{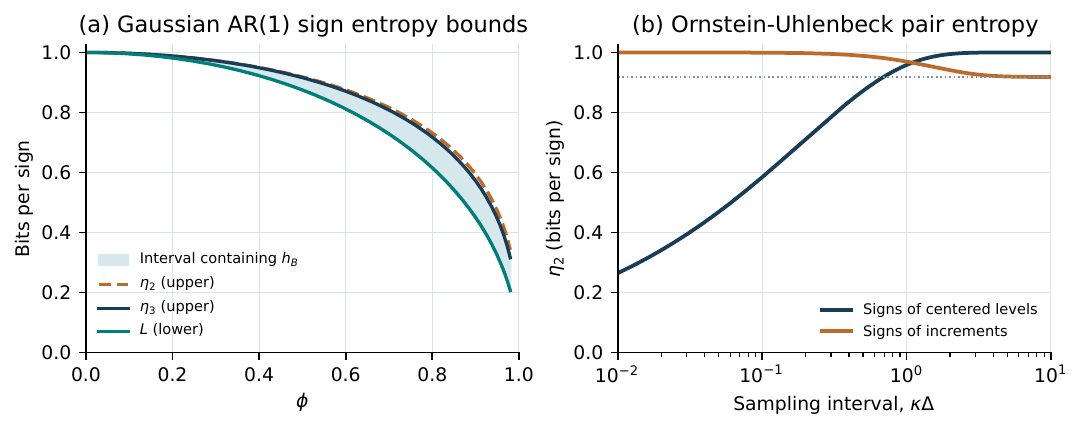}
\caption{Analytical sign-entropy benchmarks, not market estimates. (a) Gaussian AR$(1)$: the full entropy rate lies between the lower bound $L(\phi)$ and the exact three-symbol conditional entropy $\eta_3$; $\eta_2$ is a looser upper bound. (b) Stationary Ornstein--Uhlenbeck: the exact \emph{pair} conditional entropy of signs of centered levels and of increments changes differently with sampling interval. No plotted pair or three-symbol curve is asserted to equal the full entropy rate. Numerical quadrature evaluates $L$; the remaining curves follow directly from the displayed formulas.}
\label{fig:models}
\end{figure}

The signs of \emph{increments} $R_n=X_{n\Delta}-X_{(n-1)\Delta}$ answer a different question. Direct differencing of the covariance gives
\begin{equation}
\operatorname{Var}(R_n)=2v(1-a),\qquad
\operatorname{Cov}(R_n,R_{n-k})=-v(1-a)^2a^{k-1},\qquad
\rho_R(k)=-\frac{1-a}{2}a^{k-1},\quad k\ge1.
\label{eq:ouincrements}
\end{equation}
Thus the pair entropy of increment signs is $f(-(1-a)/2)$, with reversals rather than persistence. At fine resolution it is close to one; this is a statement about $\eta_2$, not an exact entropy-rate formula. At widely spaced observations, level signs approach independent fair signs, whereas adjacent increments still share an endpoint: their pair entropy approaches $f(-1/2)=\hb(1/3)\simeq0.9183$. Figure~\ref{fig:models} illustrates this distinction. 

\paragraph{Fractional Gaussian noise.}
Fractional Gaussian noise provides a different benchmark. For increments of fractional Brownian motion with Hurst parameter $H\in(0,1)$ \citep{MandelbrotVanNess1968},
\begin{equation}
\rho_H(k)=\frac12\bigl(|k+1|^{2H}-2|k|^{2H}+|k-1|^{2H}\bigr),
\qquad \eta_2=f(2^{2H-1}-1).
\label{eq:fgn}
\end{equation}
At $H=1/2$ the signs are independent; otherwise their pair entropy is below one. Self-similarity and stationary increments imply that non-overlapping block sums, divided by the positive factor $\ell^H$, have the same joint law as the original increments. Consequently, their entire sign law and entropy rate are invariant under this aggregation. This supplies an exact contrast to short-memory aggregation benchmarks and connects with the model-based analysis of Brouty and Garcin \citep{BroutyGarcin2024}. 

\begin{table}[t]
\caption{Model benchmarks for binary signs. The function $f$ is defined in Equation~\eqref{eq:gaussiansigns}. All formulas concern population quantities under the stated assumptions and sampling rules.}
\label{tab:models}
\small\renewcommand{\arraystretch}{1.14}
\begin{tabularx}{\linewidth}{@{}>{\raggedright\arraybackslash}p{3.4cm}YY@{}}\toprule
Model / signed variable & Exact statement or computable bound & Interpretive consequence \\\midrule
Independent innovations; $p=\Prob(X_t>0)$ & $h_B=\hb(p)$ & Independence does not imply fair signs.\\
Centered Gaussian AR$(1)$ returns & $L(\phi)\le h_B\le\eta_3\le f(\phi)$ & A Markov amplitude process need not have Markov signs.\\
Centered Gaussian MA$(1)$ returns & $\eta_2=f(\theta/(1+\theta^2))$ & Finite covariance memory does not close the sign-entropy calculation.\\
Centered Gaussian ARMA returns & Orthant probabilities from the full correlation matrix & Pair entropy is generally only an upper bound.\\
Zero-location ARCH/GARCH; independent symmetric innovations & $h_B=1$ & Persistent volatility can be invisible in signs.\\
Black--Scholes log returns on disjoint intervals & Equation~\eqref{eq:bsentropy}; independent signs & Drift produces marginal imbalance without memory.\\
Stationary OU centered levels / increments & $\eta_2=f(a)$ / $f(-(1-a)/2)$ & State signs and return signs have different dynamics.\\
Fractional Gaussian noise & $\eta_2=f(2^{2H-1}-1)$; full sign law invariant under block aggregation & Short-memory aggregation laws are not universal.\\\bottomrule
\end{tabularx}
\end{table}

Table~\ref{tab:models} summarizes these benchmarks. A sign deficit relative to a fair coin may reflect drift, linear dependence, mean reversion or observation noise; its absence may coexist with strongly predictable volatility. These benchmarks help distinguish directional predictability from other forms of organization in financial observations.

\section{Empirical Predictability from Daily to Transaction-Level Data}
\label{sec:daily}
\subsection{Daily records and changing market regimes}
Early applications establish a recurring research design: encode returns, quantify their organization and compare markets or time periods. Molgedey and Ebeling study local order and predictability, while London, Evans and Turner examine conditional entropy in financial time series \citep{Molgedey2000,London2001}. Shmilovici, Alon-Brimer and Hauser \citep{Shmilovici2003} use a context-tree compressor on 13 international stock indices and the constituents of the Tel-Aviv 25 index, reporting significant compression for ten index series and substantial fractions of the individual stocks. Giglio et al.\ \citep{Giglio2008} likewise use algorithmic-complexity proxies for relative efficiency, and Shmilovici et al.\ \citep{Shmilovici2009} extend the compression approach to intraday foreign exchange.

Risso compares 20 stock markets over 1997--2007 using symbolic Shannon entropy \citep{Risso1}. A related study of Japan, Malaysia, Russia, Mexico and the United States connects local entropy with the occurrence of stock-market crashes through a logit model \citep{Risso2008}. Lower measured efficiency is associated with higher crash probability in that sample. The studies illustrate how entropy can describe the degree of statistical regularity as a time-varying characteristic of a market.

Multiscale entropy brings the observation horizon into the analysis of long historical records, including the Dow Jones index \citep{Alvarez2012}. Patra and Hiremath \citep{Patra2022} study 87 markets over 1994--2017 with approximate entropy and document evolving efficiency and regional heterogeneity. Commodity applications include the Shannon-entropy study of crude oil by Mensi et al.\ \citep{Mensi}. During the COVID-19 episode, Wang and Wang \citep{Wang2021} report a decline in efficiency indicators for the S\&P 500, gold, Bitcoin and the US Dollar Index in February--March 2020, using refined composite multiscale fuzzy entropy. The magnitudes and recovery patterns differ across markets. Brouty and Garcin \citep{BroutyGarcin2024} relate information measures to fractional Brownian models and compare daily and intraday applications. Recent cryptocurrency studies use daily directional strings and complexity--entropy planes \citep{Pinto2025}, or compare ordinal and Fisher-information measures of closing prices \citep{Fernandes2025}. Together, these studies show that the statistical organization of financial time series evolves across assets, regimes and time scales.

\subsection{Intraday observations and sources of regularity}
In calendar time, observations are recorded at regular intervals, for example once per minute; the number of trades in each interval varies. In transaction time, successive observations correspond to a fixed number of executions, so the elapsed time between observations varies with trading activity. Price-change time excludes zero changes; volume and other activity clocks define still different records. Random durations can be informative, so a time change need not preserve entropy or independence \citep{Engle00}.

Cleaning precedes statistical interpretation. Corrections, cancellations, duplicate messages, corporate actions, session boundaries and timestamp ties can all create artificial patterns \citep{Brownlees2006}. Trades with identical timestamps may be separate executions of the same economic order. Arbitrarily reordering them changes the sign sequence. Transaction prices, bid and ask quotes and their midpoint also contain different information about trading and price formation.

Intraday periodicity and volatility clustering create predictable magnitudes \citep{Andersen1997}. With fixed thresholds, a low-volatility interval contributes many central symbols, reducing conditional entropy even when innovations have unpredictable signs. Positive volatility standardization preserves nonzero signs exactly, but changes magnitude-based symbols. The invariance in Equation~\eqref{eq:garchsign} explains why zero-location volatility clustering can be invisible in signs. Positive rescaling does not remove drift, directional effects already present in the return law, selection through zeros or microstructure dependence.

Price discreteness and staleness deserve separate treatment. Rounding can produce a zero return while a latent efficient price moves; inactivity can leave the recorded price unchanged because no informative execution occurs. The econometrics of zeros and stale prices provides ways to distinguish these mechanisms under explicit assumptions \citep{Bandi2020,Kolokolov2020}. Removing zeros creates a sequence indexed by price changes rather than by the original sampling clock. Retaining them captures the persistence of inactivity as well as that of price movements.

In block-entropy estimation, gaps can be handled by counting words only within uninterrupted observed segments, as in \citet{shternshis2022measuring}. This preserves the original adjacency of observations.

For illustration, an observed log price can be written $Y_i=X_i+u_i$, with latent efficient price $X_i$ and pricing noise $u_i$. Then
\begin{equation}
\Delta Y_i=\Delta X_i+u_i-u_{i-1}.
\label{eq:noise}
\end{equation}
Even with independent efficient increments and independent noise, adjacent observed returns have negative covariance. Bid--ask effects thus create predictable reversals without requiring predictable efficient-price increments \citep{roll84}. The same noise motivates econometric sampling and volatility-estimation methods \citep{ait2005often,bandi2008microstructure}.

Order-flow persistence supplies another source of structure. Long memory of buy/sell order signs should not be confused with long memory of price-return signs: liquidity and price impact can offset persistent trading pressure \citep{Lillo04,Bouchaud09}. Filtering with a volatility or ARMA model allows an entropy analysis of the regularity remaining after these mechanisms have been taken into account.

\subsection{Empirical evidence at high and ultra-high frequency}
\label{sec:hfevidence}

The high-frequency literature carries forward several distinct daily-data traditions. Shmilovici et al.\ \citep{Shmilovici2009} use universal compression for intraday foreign-exchange records, asking whether recurrence survives at a finer sampling scale. Aghamohammadi et al.\ \citep{Aghamohammadi2014} examine the variety of ordinal micro-patterns, providing a representation that differs from binary return signs. Sensoy \citep{Sensoy2019} uses permutation entropy to compare Bitcoin markets quoted in US dollars and euros, reporting variation with frequency and time. 

The forecasting target can also differ. Pel\'e and Mazurencu-Marinescu-Pele \citep{Pele2019} use high-frequency entropy to forecast Bitcoin's daily value at risk. This links intraday observations to a daily risk-management task, rather than treating entropy solely as an efficiency score. The distinction parallels the model benchmarks in Section~\ref{sec:models}: directional uncertainty, amplitude dynamics and risk forecasts can carry different information. A further line of work explicitly models the intraday mechanisms contributing to symbolic regularity, as the following studies illustrate.

Calcagnile, Corsi and Marmi \citep{Calcagnile} develop a structured analysis of 55 exchange-traded funds at one- and five-minute frequencies. Binary and quantile-based ternary representations separate directional dependence from magnitude effects. Intraday seasonality, volatility clustering and ARMA-type microstructure components are examined in sequence. In their dataset and decomposition, the average attributed regularity shares are approximately 18\%, 62\% and 20\%, respectively. These figures demonstrate the importance of volatility for that representation; they are not universal or order-independent decompositions. The link between lower entropy and larger relative tick size connects a statistical score to market design.

Shternshis, Mazzarisi and Marmi \citep{shternshis2022measuring} extend the filtering approach to one-minute ETF records, emphasizing excess zero returns and entropy estimation in the presence of gaps. They identify excess zero returns, treat them as missing observations and adapt the empirical-frequency estimator to gaps. After filtering the daily pattern, heteroskedasticity, stale prices and microstructure noise, the share of rejected asset-weeks is only slightly above 1\%, against a nominal significance level of 1\%. Here residual regularity refers to the departures from the random benchmark that remain after the filtering procedure.

The same authors study 18 Moscow-listed stocks over 2012--2021 at one-minute resolution \citep{Moscow2022}. They combine volatility and staleness estimation with three- and four-symbol encodings, monthly testing and entropy-based comparisons across stocks. The authors report that about 80\% of the months are classified as inefficient by their entropy procedure. Their measures of co-movement and KL-based comparisons also reveal sector-related patterns. The more frequent departures than in the ETF study suggest substantial differences across the markets studied, during their respective sample periods.

Shternshis and Marmi \citep{shternshis2025price} move to executed transactions for nine US assets over 80 trading days in 2022. Their KL-based test permits unequal symbol probabilities and explicitly uses overlapping symbolic words. Predictability generally becomes less detectable as more transactions are aggregated. Both persistent and reversing directions occur, and detected days tend to differ in trading activity. The study links entropy diagnostics with microstructure mechanisms, while recognizing that subsecond predictability is not a guarantee of executable profit.

Hou et al.\ \citep{Hou2017} study minute-by-minute log returns of the Shanghai and Shenzhen composite indices from January 2003 to August 2016. They compute daily permutation entropy (illustrated for embedding dimension five and delay one) and extract a slowly varying trend using an adaptive filter with a 131-day resolution. Two extended periods of declining entropy, starting in 2006 and 2014, encompass large market rises followed by crashes. This complements Risso's daily-return evidence by using intraday ordinal patterns to track changes of market organization before and during episodes of stress. The authors propose these changes as potential warning indicators.

\subsection{Liquidity and unusual trading activity}
Market liquidity is the ability to trade promptly and in size without substantially moving the price; market depth refers to the quantities available near current prices. Entropy also describes the balance of market activity. Olbr\'{y}s and Ostrowski \citep{OlbrysOstrowski2021} propose an entropy-based market-depth indicator, defined for a given observation interval by
\begin{equation}
\mathrm{EMD}=\hb(p_b),\qquad p_b=\frac{V_b}{V_b+V_s},
\end{equation}
where $V_b$ and $V_s$ are the volumes of buyer- and seller-initiated transactions classified by the Lee--Ready algorithm. The indicator is maximal when classified buy and sell volumes balance. Using second-stamped transaction data for 20 Warsaw-listed stocks in 2005--2016, they examine differences across equities, intraday seasonality and robustness across subperiods. This is an application of marginal Shannon entropy to the distribution of trade volume between the two sides, and provides a proxy for realized liquidity rather than an entropy rate of return signs.

Zwydak et al.\ \citep{Zwydak2026} combine approximate entropy with autocorrelation, multifractal and detrended cross-correlation analysis of minute returns, volumes and transaction counts for BTC, ETH and XRP traded on four cryptocurrency exchanges in April--June 2025. They identify an unusual regime on Bitget for BTC and ETH after mid-May: transaction counts increase sharply without a proportional increase in volume or price fluctuations. Rolling approximate entropy (seven-day windows, $m=2$, delay one) and the other measures reveal higher short-pattern irregularity and weaker dependence involving transaction counts, consistent with a noise-like component in trading activity. The analysis illustrates how increasing apparent randomness may signal an anomaly in market organization, rather than higher informational efficiency. The authors interpret the evidence as consistent with artificial activity, without claiming direct identification of wash trades. This distinction is also relevant to the assessment of cryptocurrency markets as entropy sources in Section~\ref{sec:beacons}.

Table~\ref{tab:evidence} brings together the principal empirical applications reviewed here, grouped by the market variable and sampling scheme.
\begin{table}[t]
\caption{Selected applications of entropy to high-frequency market data.}
\label{tab:evidence}
\small\renewcommand{\arraystretch}{1.13}
\begin{tabularx}{\linewidth}{@{}>{\raggedright\arraybackslash}p{3.4cm}YY@{}}\toprule
Study & Data / representation & Main contribution \\\midrule
Shmilovici et al.\ \citep{Shmilovici2009} & Intraday foreign exchange; compression & Recurring patterns through universal coding.\\
Hou et al.\ \citep{Hou2017} & Chinese indices; minute log returns, daily PE & Entropy declines during two episodes of market stress.\\
Calcagnile et al.\ \citep{Calcagnile} & 55 ETFs; 1- and 5-minute returns & Sequential filtering; binary and ternary entropy; tick-size link.\\
Olbr\'{y}s--Ostrowski \citep{OlbrysOstrowski2021} & 20 Warsaw stocks; classified trade volumes & Marginal entropy as a realized market-depth proxy.\\
Shternshis et al.\ \citep{shternshis2022measuring,Moscow2022} & One-minute ETF and Moscow stock returns & Volatility, staleness and microstructure; residual regularity.\\
Shternshis--Marmi \citep{shternshis2025price} & Nine US assets; 80 days; transaction signs & Independence test with unequal marginals; aggregation.\\
Sensoy \citep{Sensoy2019} & Intraday BTCUSD and BTCEUR & Frequency- and time-dependent ordinal efficiency.\\
Zwydak et al.\ \citep{Zwydak2026} & Minute returns, volume and trade counts; crypto & Complexity measures of unusual trading activity.\\
Onofri et al.\ \citep{OnofriPreprint2025} & Aggregated US tick signs & Randomness tests and Gaussian whitening benchmark.\\
Onofri et al.\ \citep{OnofriBeacon} & Eleven crypto streams; 2025 & Entropy-monitoring gate for a public beacon.\\\bottomrule
\end{tabularx}
\end{table}

\section{Entropy-Based and Randomness Tests}
\label{sec:tests}
\subsection{Estimating entropy and testing independence}
A block-entropy estimate replaces the word probabilities in Equation~\eqref{eq:block} by empirical frequencies (the plug-in estimator). Rare words may be missed in a finite sample, and the concavity of entropy makes the estimator downward biased for independent multinomial samples. With $K$ positive-probability categories and $N$ independent observations in a fixed, well-populated alphabet, the leading bias is $-(K-1)/(2N\ln2)$ \citep{Grassberger88,Paninski2003}. In time series analysis the number of potential words $a^m$ grows exponentially with block length, and overlapping words are dependent. Consistent joint-frequency estimation requires assumptions connecting source properties, $m$ and sample size \citep{Marton1994,Shields}. At the population level both $H_m/m$ and $H_m-H_{m-1}$ approach the entropy rate from above. Their empirical versions combine finite-memory approximation with estimation error.

The uniform independent-symbol model gives a direct entropy-based test. If $p_m$ is the law of a word of length $m$ and $u_m$ the uniform law, then
\begin{equation}
\KL(p_m\Vert u_m)=m\log_2a-H_m.
\label{eq:wordkl}
\end{equation}
For $n_b$ non-overlapping words of fixed length $m$ from an independent uniform source, the statistic
\begin{equation*}2n_b\ln2\,[m\log_2a-\widehat H_m]\end{equation*}
is asymptotically chi-squared with $a^m-1$ degrees of freedom \citep{shternshis2025price}. The $p$-value is the probability, under the null, of a statistic at least as large as observed. If it is smaller than the chosen significance level, the uniform-word null is rejected. In financial series, an overall excess of upward or downward changes can cause such a departure even when price directions are independent.

To test independence allowing unequal marginal symbol probabilities, Shternshis and Marmi \citep{shternshis2025price} compare the conditional distribution of the next symbol with the marginal distribution using all overlapping words. For a context $u\in\mathcal A^{m-1}$ and next symbol $s$, let $n_{us}$ count observed transitions, with row and column sums $n_u,n_s$ and total $N$. The likelihood-ratio statistic is
\begin{equation}
G^2=2\sum_{u,s:n_{us}>0}n_{us}\ln\frac{n_{us}N}{n_un_s}
=2N\ln2\,\widehat I(\text{context};\text{next symbol}).
\label{eq:gtest}
\end{equation}
Under the independence null, for fixed $m$ and strictly positive symbol probabilities, the Markov-likelihood argument gives asymptotic degrees of freedom $(a^{m-1}-1)(a-1)$. The alternative allows different transition probabilities for different contexts. This test detects temporal predictability relative to an independent process with the same marginal probabilities. The distinction between fixed $m$ asymptotics and the choice of a growing word length matters for finite records. Brouty and Garcin \citep{brouty2023statistical} develop another information-based test of market efficiency.

\subsection{Reference sequences and complementary diagnostics}
When a theoretical null distribution is difficult to derive, simulated reference sequences (often called surrogates) provide an empirical distribution for the statistic. Shuffling observations gives reference sequences with the same marginal distribution but randomized order. Iterative amplitude-adjusted surrogates \citep{Schreiber1996} target hypotheses based on a linear process and a transformation of its amplitudes. Model-based simulation can also reproduce volatility and market microstructure features. These techniques help interpret entropy estimates alongside runs tests, variance-ratio tests \citep{LoMacKinlay1988}, and general independence tests such as BDS \citep{BDS1996}. Multiple comparisons across stocks, windows and tests can be treated by procedures such as false-discovery-rate control \citep{BH1995}, with the dependence among the tests taken into account.

\subsection{Random-number-generator diagnostics}
The analogy between an efficient market and a random-number generator suggests testing return strings for patterns that would be unusual in a sequence of independent fair bits. Doyle and Chen \citep{doyle2013patterns} use the overlapping serial test for 76 daily stock-market indices, and Noakes and Rajaratnam \citep{noakes2016testing} apply the approach to the Johannesburg Stock Exchange. Moews \citep{moews2024random} analyzes Nasdaq stocks by year and by company, using a pseudorandom generator as a reference and documenting changes across years and heterogeneity across stocks.

The NIST Statistical Test Suite and TestU01 \citep{Bassham_Rukhin_Soto_Nechvatal_Smid_Barker_Leigh_Levenson_Vangel_Banks_etal._2010,testu01} extend this approach to families of tests. Frequency tests examine the balance of bits; serial and approximate-entropy tests compare word frequencies; runs tests examine persistence and alternation; spectral and linear-complexity tests look for other patterns. The tests have different sample-size requirements and target different alternatives. A non-rejection is evidence of compatibility with the tested properties at the available length, rather than proof of randomness. The next section illustrates their use on financial sequences as the number of transactions per observation increases.

\section{Temporal Aggregation and the Emergence of Statistical Randomness}
\label{sec:aggregation}
\subsection{An analytically transparent benchmark}
Let $X_i$ now denote centered tick \emph{returns}, with stationary covariance $\gamma(k)$. Form non-overlapping sums and their signs,
\begin{equation}
A_j^{(\ell)}=\sum_{i=(j-1)\ell+1}^{j\ell}X_i,
\qquad B_j^{(\ell)}=\mathbf1\{A_j^{(\ell)}>0\}.
\label{eq:aggregate}
\end{equation}
For a Gaussian process zeros have probability zero; real-data zeros require a separate rule. Non-overlap is essential: sliding $\ell$-tick sums sampled every transaction share $\ell-1$ increments, generating dependence even from independent tick returns. Classical aggregation theory provides the covariance starting point \citep{tiao1972asymptotic}; the Gaussian sign-whitening analysis below follows \citet{OnofriPreprint2025}.

\begin{figure}[t]
\centering
\includegraphics[width=\linewidth]{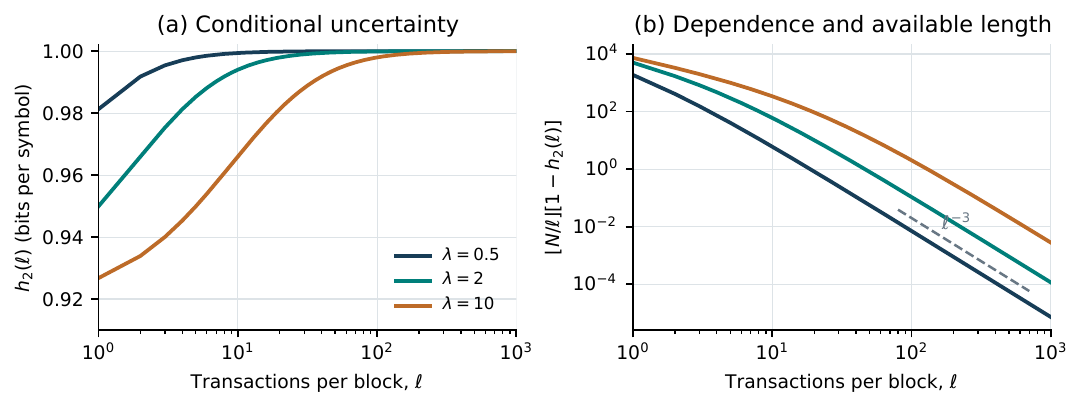}
\caption{Analytical illustration, not financial-data estimates. Gaussian efficient increments plus independent price noise give Equation~\eqref{eq:arcsine}. (a) The exact two-symbol conditional entropy $h_2(\ell)$ approaches one as non-overlapping aggregation grows. It is an upper bound on the full entropy rate. (b) For a fixed record of $N=10^5$ ticks, the diagnostic $\lfloor N/\ell\rfloor[1-h_2(\ell)]$ declines because both dependence and the number of observations fall. Its large-$\ell$ behavior is proportional to $\ell^{-3}$. This is a signal-size proxy, not a calibrated rejection threshold. Curves are generated directly from the displayed formulas; code is supplied.}
\label{fig:aggregation}
\end{figure}

Consider a Gaussian version of Equation~\eqref{eq:noise}, $X_i=e_i+u_i-u_{i-1}$, with mutually independent, independent-over-time $e_i$ and $u_i$, variances $\sigma_e^2>0$ and $\sigma_u^2$, and $\lambda=\sigma_u^2/\sigma_e^2$. Direct summation gives
\begin{equation}
\rho_\ell=\operatorname{Corr}(A_j^{(\ell)},A_{j+1}^{(\ell)})
=-\frac{\lambda}{\ell+2\lambda},\qquad
q_\ell=\E[(2B_j^{(\ell)}-1)(2B_{j+1}^{(\ell)}-1)]
=\frac{2}{\pi}\arcsin\rho_\ell.
\label{eq:arcsine}
\end{equation}
The second equality is the Gaussian sign identity from Equation~\eqref{eq:gaussiansigns} \citep{vanvleck1966spectrum}. Symmetry implies that the two-symbol conditional entropy is exactly
\begin{equation}
h_2(\ell):=H(B_{j+1}^{(\ell)}\mid B_j^{(\ell)})
=\hb\!\left(\frac{1+q_\ell}{2}\right),\qquad
1-h_2(\ell)\sim\frac{2\lambda^2}{\pi^2\ln2}\ell^{-2}.
\label{eq:pairentropy}
\end{equation}
The full sign entropy rate satisfies $h(\ell)\le h_2(\ell)$. Gaussian signs are generally not first-order Markov, so the exact pair formula is not an exact formula for the entropy rate. Figure~\ref{fig:aggregation} deliberately plots $h_2$, keeping this distinction visible.

\subsection{Short-memory whitening and finite-sample detectability}

For a centered stationary Gaussian tick-return process with exponentially decaying covariance $|\gamma(k)|\le C r^{|k|}$, $0<r<1$, and positive long-run variance, define
\begin{equation}
\sigma_{\mathrm{LR}}^2=\sum_{k\in\mathbb Z}\gamma(k)>0,
\qquad \kappa=\frac{\sum_{k\ge1}k\gamma(k)}{\sigma_{\mathrm{LR}}^2}.
\end{equation}
The covariance between neighboring block sums converges to $\sum_{k\ge1}k\gamma(k)$, while their variance grows as $\ell\sigma_{\mathrm{LR}}^2$. Correlations beyond lag one are exponentially suppressed with aggregation. Consequently, $\rho_\ell\sim\kappa/\ell$ for $\kappa\ne0$. Onofri, Shternshis and Marmi \citep{OnofriPreprint2025} prove for the \emph{full} entropy rate of the aggregated signs that
\begin{equation}
1-h(\ell)=\frac{2\kappa^2}{\pi^2\ln2}\ell^{-2}\,[1+O(\ell^{-1})],\quad \kappa\ne0;
\qquad n_\ell[1-h(\ell)]\asymp \frac{N\kappa^2}{\ell^3},
\label{eq:scaling}
\end{equation}
where $n_\ell\simeq N/\ell$ for $N$ tick returns in the continuous model. If $\kappa=0$, the theorem instead gives $1-h(\ell)=O(r^{2\ell}/\ell^2)$. The key step is showing that, to leading order, the information about a sign carried by the whole past is the information carried by the immediately preceding sign, even though the sign process is generally not Markov. The proof uses Gaussian prediction and explicit entropy bounds, beyond the pair calculation in Equation~\eqref{eq:pairentropy}.

For tests driven by small entropy deficits, the noncentrality is proportional to the sample length times the deficit. For a statistic with a fixed number of degrees of freedom computed on the whole string, such as the squared lag-one sign correlation, the detectable aggregation scale is therefore of order $(N\kappa^2)^{1/3}$; this is a finite-sample approximation, distinct from the population theorem. For the entropy-based tests of Equations~\eqref{eq:wordkl} and~\eqref{eq:gtest}, whose word length grows with the string, it grows more slowly, asymptotically as $N^{3/11}$ \citep{OnofriPreprint2025}.
Greater trading activity can make weak memory detectable at larger aggregation levels. Persistent long-memory models, zero long-run variance and nonzero drift produce different behavior; fractional Gaussian noise, for instance, preserves its sign law under aggregation (Section~\ref{sec:models}).

\subsection{Evidence from transaction-level randomness tests}
Onofri et al.\ \citep{OnofriPreprint2025} apply the NIST suite, the Alphabit and Rabbit batteries of TestU01 \citep{testu01}, and the two entropy-based tests of Equations~\eqref{eq:wordkl} and~\eqref{eq:gtest} to the nine US assets considered by Shternshis and Marmi \citep{shternshis2025price}.
They aggregate LOBSTER transaction prices over $\ell=1,\ldots,100$ trades, encode positive and negative changes by bits, and discard zero changes. The $\ell$ starting offsets give alternative non-overlapping strings, which share underlying trades and are therefore dependent. They concatenate the daily strings within each month. Before testing market data, they select battery components using reference strings of lengths 50,000, 100,000, 500,000 and one million bits, obtained from a quantum generator, Linux's pseudorandom generator and the deterministic M\"obius function (after discarding zeros).
At each length they retain tests for which at most 2\% of reference strings from each source fail at significance level 1\% \citep{OnofriPreprint2025}.

The results show increasing compatibility with randomness under aggregation, with non-monotone behavior for stocks with a relatively large tick size. For Carnival, Ford, Intel and Snap, the greatest predictability is observed at intermediate scales (roughly five to ten trades); bid--ask reversals can initially mask a persistent component. For highly active assets such as Apple and Tesla, some tests still reject at $\ell=100$, and the observed sign correlations decay more slowly than the short-memory Gaussian benchmark. Both the strength of the residual dependence and the length of the record contribute to this result. The study also reports directional frequency imbalances, which can be removed retrospectively by median centering. The analysis thus connects the tick-size effects identified in earlier ETF studies \citep{Calcagnile} with the time scale at which market records begin to resemble the output of a random-number generator.

\section{Financial Streams as Sources of Public Randomness}
\label{sec:beacons}
\subsection{From passing tests to adversarial unpredictability}
A randomness beacon releases publicly verifiable values that should be unpredictable before a specified time and resistant to bias. Clark and Hengartner \citep{10.5555/1924892.1924895} analyze financial data for this purpose. The motivation is different from testing market efficiency: a source may contain exploitable regularities and still supply fresh uncertainty, while an apparently random public record may be predictable to a privileged observer.

For a discrete source $X$, min-entropy is $\Hmin(X)=-\log_2\max_x\Prob(X=x)$: if the most probable outcome has probability $2^{-k}$, a single optimal guess succeeds with probability $2^{-k}$. With classical adversarial side information $Z$, an operational quantity is the average conditional min-entropy \citep{DodisORS2008}
\begin{equation}
\widetilde H_{\infty}(X\mid Z)
=-\log_2\sum_z\Prob(Z=z)\max_x\Prob(X=x\mid Z=z).
\label{eq:minentropy}
\end{equation}
The optimal average guessing probability is $2^{-\widetilde H_{\infty}(X\mid Z)}$. Unconditional Shannon entropy, an estimated entropy rate and this conditional quantity are distinct. In particular, a deterministic stream known to its producer can pass selected statistical tests while supplying no uncertainty to that producer. NIST's testing and entropy-source guidance treats statistical diagnostics and source assessment as different tasks \citep{Bassham_Rukhin_Soto_Nechvatal_Smid_Barker_Leigh_Levenson_Vangel_Banks_etal._2010,NIST90B}.

For a fresh independent public seed and an appropriate universal hash family, the leftover-hash principle bounds the statistical distance from a uniform output by
\begin{equation}
\epsilon\le\tfrac12\sqrt{2^{n-k}},\qquad
k=\widetilde H_{\infty}(X\mid Z),
\label{eq:lhl}
\end{equation}
for an $n$-bit output under the classical assumptions \citep{Barak2011}. A public seed is not required to be secret, but its independence from the source is essential; an attacker-aware source adapting to a permanently fixed seed needs additional analysis. Hashing cannot create missing entropy. A public beacon also cannot by itself provide a secret key after its output is released.

\subsection{A high-frequency financial randomness beacon}
Onofri, Shternshis, Marmi and Clark \citep{OnofriBeacon} propose a beacon drawing on continuously traded cryptocurrencies. The source consists of signs of strict trade-to-trade price changes. For multiple assets the bits are interleaved by transaction timestamp; the combined string is analyzed directly rather than adding separate estimates for each asset. The work considers a configurable window of duration $\tau$. For its realized binary string $b$ of length $N$, with overlapping $m$-word frequencies $\widehat p_w$, the normalized Shannon estimate and the empirical gate statistic are
\begin{equation}
\widehat h=-\frac{1}{m}\sum_w\widehat p_w\log_2\widehat p_w,
\qquad E^-(b)=N(\widehat h-3\widehat\sigma_h),
\end{equation}
where the standard error $\widehat\sigma_h$ is computed using the block-frequency estimator. The circuit breaker emits a failure flag when the adjusted estimate is below the gate threshold; otherwise the protocol proceeds to compute an output.

The empirical study uses all trades for eleven Binance spot-market cryptocurrency pairs in 2025. For a 256-bit output, the authors set the gate threshold to 512 bits. Approximately 20\% of five-minute BTCUSDT-only windows fail this threshold, whereas none of the 105,120 five-minute windows of the pooled stream fail; the minimum adjusted estimate is 701 bits and the median is 4232 bits. The result illustrates the role of pooling and trading intensity in accumulating uncertainty in short calendar-time windows. In this application entropy per unit time, rather than entropy per observation alone, is the relevant resource. These numbers describe the historical sample, rather than the guaranteed capacity of a future window.

A crucial distinction is made in the work between the empirical gate and the source assumption used for security. The gate uses a finite-block estimate of unconditional Shannon entropy. Its standard-error calculation uses a multinomial approximation for word counts, whose overlap may affect uncertainty; finite-block and entropy-rate estimates also differ. Security requires a separate lower bound on average conditional min-entropy of the window, given the adversary's information and actions. Since Shannon entropy is at least unconditional min-entropy, adequate Shannon entropy is a necessary population-level condition for adequate min-entropy, but the reverse implication does not hold. The empirical gate is a practical monitoring mechanism, not a min-entropy certificate.

\subsection{Verifiability and resistance to bias}
The proposed construction adapts the delay-based approach of Landis and Bonneau \citep{Landis2025}. After the window passes the gate, its reference string is hashed together with the epoch identifier and the previous seed, under domain separation; the resulting seed is processed by a verifiable delay function (VDF), and the delayed value is hashed again to obtain the beacon output. The VDF produces a proof that can be efficiently checked \citep{Boneh2018}. The delay is chosen to dominate the period during which the adversary can still influence the reading (delay dominance), so that the adversary cannot evaluate candidate outputs while it can still change the trades. The two hash operations are modeled as domain-separated random-oracle queries in the preprint's security analysis; the required uncertainty comes from the source assumption, rather than from the delay itself.

In addition to a version with a publisher assumed to report the venue's data faithfully, the work studies a consensus variant: a registry of reporters exchanges readings during a bounded agreement phase and a majority determines the reference string, with a failure if agreement is unavailable. This addresses discrepancies between live and archived feeds and the risk that a publisher selects a favorable record. The security results hold in the random-oracle model under four assumptions: an honest publisher or an honest reporting majority, delay dominance, a lower bound on the min-entropy of the window conditional on the adversary's view, and reading accuracy. The bound on the bias of the published values is also divided by a lower bound $p_{\min}$ on the probability that an epoch produces an output, which accounts for an adversary who closes the gate selectively \citep{OnofriBeacon}. The two constructions illustrate why the use of high-frequency markets as public randomness sources is simultaneously a statistical and a protocol-design problem. The evidence on anomalous trading activity in Section~\ref{sec:daily} gives further motivation for assessing the quality of the source market independently of its apparent randomness.

\section{Conclusions}
Information theory entered finance through the connection between information and capital growth. The study of financial time series extends this connection by asking how much uncertainty remains about future price changes once the past is known. Different representations and entropy measures give complementary views of this question: symbolic entropy quantifies uncertainty in words, ordinal and amplitude-pattern methods describe recurrence, and distributional entropy characterizes the dispersion of market variables.

The stochastic benchmarks explain why the representation and observation scale are important. Linear dependence produces regularities in Gaussian return signs, whereas predictable volatility in a zero-location ARCH or GARCH model can coexist with independent fair signs. At intraday frequencies, volatility patterns, price staleness, discreteness and market microstructure contribute to measured predictability. Empirical studies from daily indices to executed transactions show that regularity varies across markets, assets and periods. Entropy-based liquidity indicators and the analysis of unusual trading activity extend the same mathematical tools to the organization of market activity itself.

Statistical tests make this connection quantitative: independence tests distinguish marginal imbalance from serial dependence, and random-number-generator diagnostics reveal patterns that individual entropy estimates may overlook. Temporal aggregation provides a mechanism for the emergence of randomness. In short-memory Gaussian models with positive long-run variance, the entropy deficit of aggregated signs has a precise asymptotic scaling; transaction-level evidence illustrates the role of this mechanism and the departures associated with more persistent dynamics.

The public randomness application brings the discussion full circle. Price unpredictability, first studied because it limits the value of forecasting, can become a resource for other applications. High-frequency markets offer a continuous stream of observations, but a verifiable beacon requires a source of uncertainty relative to an adversary and a protocol that protects the integrity of the output. The distinction between statistical randomness and adversarial unpredictability thus complements the distinction between statistical regularity and economic efficiency. Together these connections give entropy a central role in understanding how information is generated, transmitted and incorporated into financial markets.
\vspace{6pt} 





\authorcontributions{Conceptualization, Writing - original draft: SM, Writing - review \& editing: AS, SO}

\funding{This research received no external funding.}

\institutionalreview{Not applicable}

\dataavailability{This review introduces no new financial dataset. Code for both analytical figures is submitted as a supplementary material. Access conditions for the original datasets are described in the cited studies.}

\acknowledgments{During the preparation of this manuscript, the authors used ChatGPT for the purposes of generating text, graphics, and literature search. The authors have reviewed and edited the output and take full responsibility for the content of this publication.}

\conflictsofinterest{The authors have no competing interests.} 



\begin{adjustwidth}{-\extralength}{0cm}

\reftitle{References}


\bibliography{references}

@article{Fama,
 author = {Eugene F. Fama},
 journal = {J. Finance},
 number = {2},
 pages = {383--417},
 publisher = {[American Finance Association, Wiley]},
 title = {Efficient Capital Markets: A Review of Theory and Empirical Work},
 volume = {25},
 year = {1970},
 doi     = {10.2307/2325486}
}

@article{Lo04,
  title={The adaptive markets hypothesis},
  author={Lo, Andrew W},
  journal={The Journal of Portfolio Management},
  volume={30},
  number={5},
  pages={15--29},
  year={2004},
  publisher={Institutional Investor Journals Umbrella},
  doi={10.3905/jpm.2004.442611}
}

@article{Cont,
author = { R.  Cont},
title = {Empirical properties of asset returns: stylized facts and statistical issues},
journal = {Quantitative Finance},
volume = {1},
number = {2},
pages = {223-236},
year  = {2001},
publisher = {Routledge},
doi = {10.1080/713665670}
}

@article{Engle00,
 author = {Robert F. Engle},
 journal = {Econometrica},
 number = {1},
 pages = {1--22},
 publisher = {[Wiley, Econometric Society]},
 title = {The Econometrics of Ultra-High-Frequency Data},
 volume = {68},
 year = {2000},
 doi={10.1111/1468-0262.00091}
}

@book{hasbrouck2007,
  title={Empirical market microstructure: The institutions, economics, and econometrics of securities trading},
  author={Hasbrouck, Joel},
  year={2007},
  publisher={Oxford University Press}
}

@article{roll84,
  title={A simple implicit measure of the effective bid-ask spread in an efficient market},
  author={Roll, Richard},
  journal={The Journal of Finance},
  volume={39},
  number={4},
  pages={1127--1139},
  year={1984},
  publisher={Wiley Online Library}
}

@article{ait2005often,
  title={How often to sample a continuous-time process in the presence of market microstructure noise},
  author={A{\"\i}t-Sahalia, Yacine and Mykland, Per A and Zhang, Lan},
  journal={The Review of Financial Studies},
  volume={18},
  number={2},
  pages={351--416},
  year={2005},
  publisher={Oxford University Press}
}

@article{bandi2008microstructure,
  title={Microstructure noise, realized variance, and optimal sampling},
  author={Bandi, Federico M and Russell, Jeffrey R},
  journal={The Review of Economic Studies},
  volume={75},
  number={2},
  pages={339--369},
  year={2008},
  publisher={Wiley-Blackwell}
}

@article{Lillo04,
title = {The Long Memory of the Efficient Market},
author = {Fabrizio Lillo and J. Doyne Farmer},
volume = {8},
number = {3},
journal = {Stud. Nonlinear Dyn. Econom.},
doi = {10.2202/1558-3708.1226},
year = {2004},
lastchecked = {2023-01-19}
}

@incollection{Bouchaud09,
title = {How Markets Slowly Digest Changes in Supply and Demand},
editor = {Thorsten Hens and Klaus Reiner Schenk-Hopp{\'e}},
booktitle = {Handbook of Financial Markets: Dynamics and Evolution},
publisher = {North-Holland},
address = {San Diego},
pages = {57-160},
year = {2009},
series = {Handbooks in Finance},
issn = {15684997},
doi = {10.1016/B978-012374258-2.50006-3},
author = {Jean-Philippe Bouchaud and J. Doyne Farmer and Fabrizio Lillo}
}

@article{Calcagnile,
author = {Calcagnile, L.M. and Corsi, F. and  Marmi, S.},
year = {2020},
pages = {143-184},
title = {Entropy and Efficiency of the {ETF} Market},
volume = {55},
journal = {Comput. Econ.},
doi = {10.1007/s10614-019-09885-z}
}

@article{Risso1,
author = { Wiston Adrián Risso},
title = {The informational efficiency: the emerging markets versus the developed markets},
journal = {Applied Economics Letters},
volume = {16},
number = {5},
pages = {485-487},
year  = {2009},
publisher = {Routledge},
doi = {10.1080/17446540802216219}
}

@article{Mensi,
author = {Mensi, Walid and Aloui, Chaker and Hamdi, Manel and Nguyen, Duc Khuong},
year = {2012},
pages = {119-137},
title = {Crude oil market efficiency: An empirical investigation via the {S}hannon entropy},
volume = {129},
journal = {{\'E}conomie internationale},
doi = {10.3917/ecoi.129.0119}
}

@article{Grassberger88,
  title={Finite sample corrections to entropy and dimension estimates},
  author={Grassberger, Peter},
  journal={Physics Letters A},
  volume={128},
  number={6-7},
  pages={369--373},
  year={1988},
  publisher={Elsevier},
  doi={10.1016/0375-9601(88)90193-4}
}

@article{Kullback,
   author = {S. Kullback and R. A. Leibler},
   doi = {10.1214/aoms/1177729694},
   issue = {1},
   journal = {Ann. Math. Stat.},
   pages = {79-86},
   title = {On Information and Sufficiency},
   volume = {22},
   year = {1951},
}

@ARTICLE{Shannon,
  author={Shannon, C. E.},
  journal={Bell System Technical Journal}, 
  title={A mathematical theory of communication}, 
  year={1948},
  volume={27},
  number={3},
  pages={379-423},
  doi={10.1002/j.1538-7305.1948.tb01338.x}}

@book{cover2006elements,
  title={Elements of Information Theory},
  author={Cover, Thomas M. and Thomas, Joy A.},
  edition={2},
  publisher={Wiley-Interscience},
  address={Hoboken, NJ},
  year={2006}
}

@article{testu01,
	title={{TestU01}: A {C} Library for {E}mpirical {T}esting of {R}andom {N}umber {G}enerators},
	author={Pierre L'Ecuyer and Richard Simard},
        journal={ACM Transactions on Mathematical Software},
        volume={33}, 
        number={4}, 
        pages={22}, 
        year={2007},
 doi={10.1145/1268776.1268777}
}

@article{Bassham_Rukhin_Soto_Nechvatal_Smid_Barker_Leigh_Levenson_Vangel_Banks_etal._2010, 
	title={A Statistical Test Suite for Random and Pseudorandom Number Generators for Cryptographic Applications}, 
	DOI={10.6028/nist.sp.800-22r1a}, 
	journal={NIST Special Publication 800-22 Revision 1a}, 
	author={Bassham, L. E. and Rukhin, A. L. and Soto, J. and Nechvatal, J. R. and Smid, M. E. and Barker, E. B. and Leigh, S. D. and Levenson, M. and Vangel, M. and Banks, D. L. and others}, year={2010}
	}

@article{doyle2013patterns,
  title={Patterns in stock market movements tested as random number generators},
  author={Doyle, John R and Chen, Catherine H},
  journal={European Journal of Operational Research},
  volume={227},
  number={1},
  pages={122--132},
  year={2013},
  publisher={Elsevier}
}

@article{moews2024random,
  title={On random number generators and practical market efficiency},
  author={Moews, Ben},
  journal={Journal of the Operational Research Society},
  volume={75},
  number={5},
  pages={907--920},
  year={2024},
  publisher={Taylor \& Francis},
 doi={10.1080/01605682.2023.2219292}
}

@article{noakes2016testing,
  title={Testing market efficiency on the {J}ohannesburg {S}tock {E}xchange using the overlapping serial test},
  author={Noakes, Michael A and Rajaratnam, Kanshukan},
  journal={Annals of Operations Research},
  volume={243},
  pages={273--300},
  year={2016},
  publisher={Springer}
}

@article{hasanhodzic2011computational,
  title={A computational view of market efficiency},
  author={Hasanhodzic, Jasmina and Lo, Andrew W and Viola, Emanuele},
  journal={Quantitative Finance},
  volume={11},
  number={7},
  pages={1043--1050},
  year={2011},
  publisher={Taylor \& Francis}
}

@article{brandouy2014computational,
  title={A computational definition of financial randomness},
  author={Brandouy, Olivier and Delahaye, Jean-Paul and Ma, Lin},
  journal={Quantitative Finance},
  volume={14},
  number={5},
  pages={761--770},
  year={2014},
  publisher={Taylor \& Francis}
}

@article{brouty2023statistical,
  title={A statistical test of market efficiency based on information theory},
  author={Brouty, Xavier and Garcin, Matthieu},
  journal={Quantitative finance},
  volume={23},
  number={6},
  pages={1003--1018},
  year={2023},
  publisher={Taylor \& Francis}
,
  doi={10.1080/14697688.2023.2211108}
}

@article{shternshis2025price,
  title={Price predictability at ultra-high frequency: Entropy-based randomness test},
  author={Shternshis, Andrey and Marmi, Stefano},
  journal={Communications in Nonlinear Science and Numerical Simulation},
  volume={141},
  pages={108469},
  year={2025},
  publisher={Elsevier}
,
  doi={10.1016/j.cnsns.2024.108469}
}

@article{shternshis2022measuring,
  title={Measuring market efficiency: The {Shannon} entropy of high-frequency financial time series},
  author={Shternshis, Andrey and Mazzarisi, Piero and Marmi, Stefano},
  journal={Chaos, solitons \& fractals},
  volume={162},
  pages={112403},
  year={2022},
  publisher={Elsevier}
,
  doi={10.1016/j.chaos.2022.112403}
}

@article{Alvarez21,
title = {A singular value decomposition entropy approach for testing stock market efficiency},
journal = {Phys. A: Stat. Mech. Appl.},
volume = {583},
pages = {126337},
year = {2021},
doi = {10.1016/j.physa.2021.126337},
author = {Jose Alvarez-Ramirez and Eduardo Rodriguez}
}

@article{Carbone22,
  title={Relative cluster entropy for power-law correlated sequences},
  author={Carbone, Anna and Ponta, Linda},
  journal={SciPost Physics},
  volume={13},
  number={3},
  pages={076},
  year={2022}
,
  doi={10.21468/SciPostPhys.13.3.076}
}

@Article{Dionisio,
AUTHOR = {Dionisio, A. and Menezes, R. and Mendes, D},
TITLE = {An econophysics approach to analyse uncertainty in financial markets: an application to the {P}ortuguese stock market},
JOURNAL = {Eur. Phys. J. B},
VOLUME = {50},
 pages = {161--164},
YEAR = {2006},
DOI = {10.1140/epjb/e2006-00113-2}
}

@article{vanvleck1966spectrum,
  title={The spectrum of clipped noise},
  author={Van Vleck, John H. and Middleton, David},
  journal={Proceedings of the IEEE},
  volume={54},
  number={1},
  pages={2--19},
  year={1966}
}

@article{tiao1972asymptotic,
  title={Asymptotic behaviour of temporal aggregates of time series},
  author={Tiao, George C.},
  journal={Biometrika},
  volume={59},
  number={3},
  pages={525--531},
  year={1972}
}

@inproceedings{10.5555/1924892.1924895,
author = {Clark, Jeremy and Hengartner, Urs},
title = {On the use of financial data as a random beacon},
year = {2010},
publisher = {USENIX Association},
address = {USA},
booktitle = {2010 International Conference on Electronic Voting Technology/Workshop on Trustworthy Elections},
pages = {1--8},
numpages = {8},
location = {Washington, DC},
series = {EVT/WOTE'10}
}

@book{Shields,
  title={The Ergodic Theory of Discrete Sample Paths},
  publisher={American Mathematical Society},
  author={Paul C. Shields},
  year={1996}
}

@article{Samuelson1965,
 author={Samuelson, Paul A.}, title={Proof That Properly Anticipated Prices Fluctuate Randomly}, journal={Industrial Management Review}, volume={6}, number={2}, pages={41--49}, year={1965}}

@article{LeRoy1989,
 author={LeRoy, Stephen F.}, title={Efficient Capital Markets and Martingales}, journal={Journal of Economic Literature}, volume={27}, number={4}, pages={1583--1621}, year={1989}}

@article{LoMacKinlay1988,
 author={Lo, Andrew W. and MacKinlay, A. Craig}, title={Stock Market Prices Do Not Follow Random Walks: Evidence from a Simple Specification Test}, journal={Review of Financial Studies}, volume={1}, number={1}, pages={41--66}, year={1988}, doi={10.1093/rfs/1.1.41}}

@article{Zhou2013,
 author={Zhou, Rongxi and Cai, Ru and Tong, Guanqun}, title={Applications of Entropy in Finance: A Review}, journal={Entropy}, volume={15}, pages={4909--4931}, year={2013}, doi={10.3390/e15114909}}

@article{Olbrys2026,
 author={Olbry{\'s}, Joanna}, title={Symbolic Time Series Analysis: A Systematic Review with Entropy-Based Applications in Finance}, journal={Information}, volume={17}, number={5}, pages={423}, year={2026}, doi={10.3390/info17050423}}

@article{Molgedey2000,
 author={Molgedey, L. and Ebeling, W.}, title={Local Order, Entropy and Predictability of Financial Time Series}, journal={European Physical Journal B}, volume={15}, pages={733--737}, year={2000}, doi={10.1007/s100510051178}}

@article{London2001,
 author={London, M. and Evans, A. and Turner, M.}, title={Conditional Entropy and Randomness in Financial Time Series}, journal={Quantitative Finance}, volume={1}, number={4}, pages={414--426}, year={2001}, doi={10.1088/1469-7688/1/4/302}}

@article{Risso2008,
 author={Risso, Wiston Adri{\'a}n}, title={The Informational Efficiency and the Financial Crashes}, journal={Research in International Business and Finance}, volume={22}, pages={396--408}, year={2008}, doi={10.1016/j.ribaf.2008.02.005}}

@article{Pincus1991,
 author={Pincus, Steven M.}, title={Approximate Entropy as a Measure of System Complexity}, journal={Proceedings of the National Academy of Sciences of the USA}, volume={88}, pages={2297--2301}, year={1991}, doi={10.1073/pnas.88.6.2297}}

@article{Richman2000,
 author={Richman, Joshua S. and Moorman, J. Randall}, title={Physiological Time-Series Analysis Using Approximate Entropy and Sample Entropy}, journal={American Journal of Physiology--Heart and Circulatory Physiology}, volume={278}, pages={H2039--H2049}, year={2000}, doi={10.1152/ajpheart.2000.278.6.H2039}}

@article{PincusKalman2004,
 author={Pincus, Steve and Kalman, Rudolf E.}, title={Irregularity, Volatility, Risk, and Financial Market Time Series}, journal={Proceedings of the National Academy of Sciences of the USA}, volume={101}, pages={13709--13714}, year={2004}, doi={10.1073/pnas.0405168101}}

@article{Oh2007,
 author={Oh, Gabjin and Kim, Seunghwan and Eom, Cheoljun}, title={Market Efficiency in Foreign Exchange Markets}, journal={Physica A}, volume={382}, pages={209--212}, year={2007}, doi={10.1016/j.physa.2007.02.032}}

@article{Costa2002,
 author={Costa, Madalena and Goldberger, Ary L. and Peng, C.-K.}, title={Multiscale Entropy Analysis of Complex Physiologic Time Series}, journal={Physical Review Letters}, volume={89}, pages={068102}, year={2002}, doi={10.1103/PhysRevLett.89.068102}}

@article{Alvarez2012,
 author={Alvarez-Ramirez, Jose and Rodriguez, Eduardo and Alvarez, Jesus}, title={A Multiscale Entropy Approach for Market Efficiency}, journal={International Review of Financial Analysis}, volume={21}, pages={64--69}, year={2012}, doi={10.1016/j.irfa.2011.12.001}}

@article{BandtPompe2002,
 author={Bandt, Christoph and Pompe, Bernd}, title={Permutation Entropy: A Natural Complexity Measure for Time Series}, journal={Physical Review Letters}, volume={88}, pages={174102}, year={2002}, doi={10.1103/PhysRevLett.88.174102}}

@article{Rosso2007,
 author={Rosso, Osvaldo A. and Larrondo, H. A. and Mart{\'i}n, M. T. and Plastino, A. and Fuentes, M. A.}, title={Distinguishing Noise from Chaos}, journal={Physical Review Letters}, volume={99}, pages={154102}, year={2007}, doi={10.1103/PhysRevLett.99.154102}}

@article{Zunino2009,
 author={Zunino, Luciano and Zanin, Massimiliano and Tabak, Benjamin M. and P{\'e}rez, Dar{\'i}o G. and Rosso, Osvaldo A.}, title={Forbidden Patterns, Permutation Entropy and Stock Market Inefficiency}, journal={Physica A}, volume={388}, pages={2854--2864}, year={2009}, doi={10.1016/j.physa.2009.03.042}}

@article{Zunino2010,
 author={Zunino, Luciano and Zanin, Massimiliano and Tabak, Benjamin M. and P{\'e}rez, Dar{\'i}o G. and Rosso, Osvaldo A.}, title={Complexity-Entropy Causality Plane: A Useful Approach to Quantify the Stock Market Inefficiency}, journal={Physica A}, volume={389}, pages={1891--1901}, year={2010}, doi={10.1016/j.physa.2010.01.007}}

@article{Aghamohammadi2014,
 author={Aghamohammadi, Cina and Ebrahimian, Mehran and Tahmooresi, Hamed}, title={Permutation Approach, High Frequency Trading and Variety of Micro Patterns in Financial Time Series}, journal={Physica A}, volume={413}, pages={25--30}, year={2014}, doi={10.1016/j.physa.2014.06.027}}

@article{Sensoy2019,
 author={Sensoy, Ahmet}, title={The Inefficiency of {Bitcoin} Revisited: A High-Frequency Analysis with Alternative Currencies}, journal={Finance Research Letters}, volume={28}, pages={68--73}, year={2019}, doi={10.1016/j.frl.2018.04.002}}

@article{Pele2019,
 author={Pel{\'e}, Daniel Traian and Mazurencu-Marinescu-Pele, Miruna}, title={Using High-Frequency Entropy to Forecast {Bitcoin}'s Daily Value at Risk}, journal={Entropy}, volume={21}, number={2}, pages={102}, year={2019}, doi={10.3390/e21020102}}

@article{Pinto2025,
 author={Pinto, Erveton P. and Pires, Marcelo A. and da Silva, Rone N. and Queir{\'o}s, S{\'i}lvio M. Duarte}, title={Cryptocurrency Time Series on the Binary Complexity-Entropy Plane: Ranking Efficiency from the Perspective of Complex Systems}, journal={Physica A}, volume={674}, pages={130699}, year={2025}, doi={10.1016/j.physa.2025.130699}}

@article{Fernandes2025,
 author={Fernandes, Leonardo H. S. and Figueir{\^o}a, Jos{\'e} R. A. and Martins, Caleb M. F. and Martins, Adriel M. F.}, title={The Battle of Informational Efficiency: Cryptocurrencies vs. Classical Assets}, journal={Physica A}, volume={664}, pages={130427}, year={2025}, doi={10.1016/j.physa.2025.130427}}

@article{LempelZiv1976,
 author={Lempel, Abraham and Ziv, Jacob}, title={On the Complexity of an Individual Sequence}, journal={IEEE Transactions on Information Theory}, volume={22}, pages={75--81}, year={1976}, doi={10.1109/TIT.1976.1055501}}

@article{Kontoyiannis1998,
 author={Kontoyiannis, I. and Algoet, P. H. and Suhov, Yu. M. and Wyner, A. J.}, title={Nonparametric Entropy Estimation for Stationary Processes and Random Fields, with Applications to {English} Text}, journal={IEEE Transactions on Information Theory}, volume={44}, pages={1319--1327}, year={1998}, doi={10.1109/18.669425}}

@article{Giglio2008,
 author={Giglio, R. and Matsushita, R. and Figueiredo, A. and Gleria, I. and Da Silva, S.}, title={Algorithmic Complexity Theory and the Relative Efficiency of Financial Markets}, journal={EPL}, volume={84}, pages={48005}, year={2008}, doi={10.1209/0295-5075/84/48005}}

@article{Shmilovici2003,
 author={Shmilovici, Armin and Alon-Brimer, Y. and Hauser, Shmuel}, title={Using a Stochastic Complexity Measure to Check the Efficient Market Hypothesis}, journal={Computational Economics}, volume={22}, pages={273--284}, year={2003}, doi={10.1023/A:1026198216929}}

@article{Shmilovici2009,
 author={Shmilovici, Armin and Kahiri, Yoav and Ben-Gal, Irad and Hauser, Shmuel}, title={Measuring the Efficiency of the Intraday Forex Market with a Universal Data Compression Algorithm}, journal={Computational Economics}, volume={33}, pages={131--154}, year={2009}, doi={10.1007/s10614-008-9153-3}}

@article{Paninski2003,
 author={Paninski, Liam}, title={Estimation of Entropy and Mutual Information}, journal={Neural Computation}, volume={15}, pages={1191--1253}, year={2003}, doi={10.1162/089976603321780272}}

@article{Marton1994,
 author={Marton, Katalin and Shields, Paul C.}, title={Entropy and the Consistent Estimation of Joint Distributions}, journal={Annals of Probability}, volume={22}, pages={960--977}, year={1994}, doi={10.1214/aop/1176988736}}

@article{Schreiber2000,
 author={Schreiber, Thomas}, title={Measuring Information Transfer}, journal={Physical Review Letters}, volume={85}, pages={461--464}, year={2000}, doi={10.1103/PhysRevLett.85.461}}

@article{Marschinski2002,
 author={Marschinski, R. and Kantz, H.}, title={Analysing the Information Flow between Financial Time Series}, journal={European Physical Journal B}, volume={30}, pages={275--281}, year={2002}, doi={10.1140/epjb/e2002-00379-2}}

@article{Dimpfl2013,
 author={Dimpfl, Thomas and Peter, Franziska Julia}, title={Using Transfer Entropy to Measure Information Flows between Financial Markets}, journal={Studies in Nonlinear Dynamics and Econometrics}, volume={17}, pages={85--102}, year={2013}, doi={10.1515/snde-2012-0044}}

@article{Barnett2009,
 author={Barnett, Lionel and Barrett, Adam B. and Seth, Anil K.}, title={Granger Causality and Transfer Entropy Are Equivalent for {Gaussian} Variables}, journal={Physical Review Letters}, volume={103}, pages={238701}, year={2009}, doi={10.1103/PhysRevLett.103.238701}}

@article{Schreiber1996,
 author={Schreiber, Thomas and Schmitz, Andreas}, title={Improved Surrogate Data for Nonlinearity Tests}, journal={Physical Review Letters}, volume={77}, pages={635--638}, year={1996}, doi={10.1103/PhysRevLett.77.635}}

@article{BDS1996,
 author={Broock, W. A. and Scheinkman, J. A. and Dechert, W. D. and LeBaron, B.}, title={A Test for Independence Based on the Correlation Dimension}, journal={Econometric Reviews}, volume={15}, pages={197--235}, year={1996}, doi={10.1080/07474939608800353}}

@article{BH1995,
 author={Benjamini, Yoav and Hochberg, Yosef}, title={Controlling the False Discovery Rate: A Practical and Powerful Approach to Multiple Testing}, journal={Journal of the Royal Statistical Society, Series B}, volume={57}, pages={289--300}, year={1995}, doi={10.1111/j.2517-6161.1995.tb02031.x}}

@article{Andersen1997,
 author={Andersen, Torben G. and Bollerslev, Tim}, title={Intraday Periodicity and Volatility Persistence in Financial Markets}, journal={Journal of Empirical Finance}, volume={4}, pages={115--158}, year={1997}, doi={10.1016/S0927-5398(97)00004-2}}

@article{Brownlees2006,
 author={Brownlees, Christian T. and Gallo, Giampiero M.}, title={Financial Econometric Analysis at Ultra-High Frequency: Data Handling Concerns}, journal={Computational Statistics and Data Analysis}, volume={51}, pages={2232--2245}, year={2006}, doi={10.1016/j.csda.2006.09.030}}

@article{Bandi2020,
 author={Bandi, Federico M. and Kolokolov, Aleksey and Pirino, Davide and Ren{\`o}, Roberto}, title={Zeros}, journal={Management Science}, volume={66}, pages={3466--3479}, year={2020}, doi={10.1287/mnsc.2019.3527}}

@article{Kolokolov2020,
 author={Kolokolov, Aleksey and Livieri, Giulia and Pirino, Davide}, title={Statistical Inferences for Price Staleness}, journal={Journal of Econometrics}, volume={218}, pages={32--81}, year={2020}, doi={10.1016/j.jeconom.2020.01.021}}

@article{Moscow2022,
 author={Shternshis, Andrey and Mazzarisi, Piero and Marmi, Stefano}, title={Efficiency of the {Moscow Stock Exchange} before 2022}, journal={Entropy}, volume={24}, pages={1184}, year={2022}, doi={10.3390/e24091184}}

@article{KimMarmi2015,
 author={Kim, Dong Han and Marmi, Stefano}, title={Distribution of Asset Price Movement and Market Potential}, journal={Journal of Statistical Mechanics: Theory and Experiment}, volume={2015}, pages={P07001}, year={2015}, doi={10.1088/1742-5468/2015/07/P07001}}

@article{Jaynes1957,
 author={Jaynes, Edwin T.}, title={Information Theory and Statistical Mechanics}, journal={Physical Review}, volume={106}, pages={620--630}, year={1957}, doi={10.1103/PhysRev.106.620}}

@article{Tsallis1988,
 author={Tsallis, Constantino}, title={Possible Generalization of {Boltzmann--Gibbs} Statistics}, journal={Journal of Statistical Physics}, volume={52}, pages={479--487}, year={1988}, doi={10.1007/BF01016429}}

@misc{OnofriPreprint2025,
 author={Onofri, Silvia and Shternshis, Andrey and Marmi, Stefano}, title={Emergence of Randomness in Temporally Aggregated Financial Tick Sequences}, year={2026}, howpublished={arXiv:2511.17479v2}, doi={10.48550/arXiv.2511.17479}, note={Preprint, version 2, 28 November 2026; with Supplementary Material}}

@misc{OnofriBeacon,
 author={Onofri, Silvia and Shternshis, Andrey and Marmi, Stefano and Clark, Jeremy}, title={High-Frequency Financial Data for Public Randomness}, year={2026}, howpublished={arXiv:2611.38999v1}, doi={10.48550/arXiv.2611.38999}, note={Preprint, version 1, 28 November 2026}}

@misc{Landis2025,
 author={Landis, Daji and Bonneau, Joseph}, title={Randomness Beacons from Financial Data in the Presence of an Active Attacker}, year={2025}, howpublished={Cryptology ePrint Archive, Paper 2025/1744}, url={https://eprint.iacr.org/2025/1744}, note={Preprint}}

@techreport{NIST90B,
 author={Turan, Meltem S{\"o}nmez and Barker, Elaine and Kelsey, John and McKay, Kerry and Baish, Mary and Boyle, Michael}, title={Recommendation for the Entropy Sources Used for Random Bit Generation}, institution={National Institute of Standards and Technology}, number={SP 800-90B}, year={2018}, doi={10.6028/NIST.SP.800-90B}}

@inproceedings{Barak2011,
 author={Barak, Boaz and Dodis, Yevgeniy and Krawczyk, Hugo and Pereira, Olivier and Pietrzak, Krzysztof and Standaert, Fran{\c c}ois-Xavier and Yu, Yu}, title={Leftover Hash Lemma, Revisited}, booktitle={Advances in Cryptology--CRYPTO 2011}, series={Lecture Notes in Computer Science}, volume={6841}, pages={1--20}, publisher={Springer}, year={2011}, doi={10.1007/978-3-642-22792-9_1}}

@inproceedings{Boneh2018,
 author={Boneh, Dan and Bonneau, Joseph and B{\"u}nz, Benedikt and Fisch, Ben}, title={Verifiable Delay Functions}, booktitle={Advances in Cryptology--CRYPTO 2018}, series={Lecture Notes in Computer Science}, volume={10991}, pages={757--788}, publisher={Springer}, year={2018}, doi={10.1007/978-3-319-96884-1_25}}

@article{Zanin2012,
 author={Zanin, Massimiliano and Zunino, Luciano and Rosso, Osvaldo A. and Papo, David},
 title={Permutation Entropy and Its Main Biomedical and Econophysics Applications: A Review},
 journal={Entropy}, volume={14}, number={8}, pages={1553--1577}, year={2012}, doi={10.3390/e14081553}}

@article{Kelly1956,
  author={Kelly, Jr., John L.},
  title={A New Interpretation of Information Rate},
  journal={Bell System Technical Journal}, volume={35}, number={4},
  pages={917--926}, year={1956}, doi={10.1002/j.1538-7305.1956.tb03809.x}
}

@article{Thorp1969,
  author={Edward O. Thorp}, title={Optimal Gambling Systems for Favorable Games},
  journal={Review of the International Statistical Institute},
  volume={37}, number={3}, pages={273--293}, year={1969}, doi={10.2307/1402118}
}

@article{AlgoetCover1988,
  author={Paul H. Algoet and Thomas M. Cover},
  title={Asymptotic Optimality and Asymptotic Equipartition Properties of Log-Optimum Investment},
  journal={Annals of Probability}, volume={16}, number={2}, pages={876--898},
  year={1988}, doi={10.1214/aop/1176991793}
}

@article{BarronCover1988,
  author={Andrew R. Barron and Thomas M. Cover},
  title={A Bound on the Financial Value of Information},
  journal={IEEE Transactions on Information Theory}, volume={34}, number={5},
  pages={1097--1100}, year={1988}, doi={10.1109/18.21241}
}

@article{Cover1991,
  author={Thomas M. Cover}, title={Universal Portfolios},
  journal={Mathematical Finance}, volume={1}, number={1}, pages={1--29},
  year={1991}, doi={10.1111/j.1467-9965.1991.tb00002.x}
}

@article{CoverShannon1998,
  author={Thomas M. Cover}, title={{Shannon} and Investment},
  journal={IEEE Information Theory Society Newsletter}, pages={10--11},
  year={1998}, note={Golden Jubilee issue, Summer},
  url={https://isl.stanford.edu/~cover/papers/paper111.pdf}
}

@article{Patra2022,
  author={Subhamitra Patra and Gourishankar S. Hiremath},
  title={An Entropy Approach to Measure the Dynamic Stock Market Efficiency},
  journal={Journal of Quantitative Economics}, volume={20}, number={2},
  pages={337--377}, year={2022}, doi={10.1007/s40953-022-00295-x}
}

@article{Wang2021,
  author={Jingjing Wang and Xiaoyang Wang},
  title={{COVID-19} and Financial Market Efficiency: Evidence from an Entropy-Based Analysis},
  journal={Finance Research Letters}, volume={42}, pages={101888},
  year={2021}, doi={10.1016/j.frl.2020.101888}
}

@article{BroutyGarcin2024,
  author={Xavier Brouty and Matthieu Garcin},
  title={Fractal Properties, Information Theory, and Market Efficiency},
  journal={Chaos, Solitons \& Fractals}, volume={180}, pages={114543},
  year={2024}, doi={10.1016/j.chaos.2024.114543}
}

@book{BrockwellDavis2016,
  author={Peter J. Brockwell and Richard A. Davis},
  title={Introduction to Time Series and Forecasting}, edition={3},
  publisher={Springer}, address={Cham}, year={2016}, doi={10.1007/978-3-319-29854-2}
}

@article{Engle1982,
  author={Robert F. Engle},
  title={Autoregressive Conditional Heteroscedasticity with Estimates of the Variance of {United Kingdom} Inflation},
  journal={Econometrica}, volume={50}, number={4}, pages={987--1007},
  year={1982}, doi={10.2307/1912773}
}

@article{Bollerslev1986,
  author={Tim Bollerslev}, title={Generalized Autoregressive Conditional Heteroskedasticity},
  journal={Journal of Econometrics}, volume={31}, number={3}, pages={307--327},
  year={1986}, doi={10.1016/0304-4076(86)90063-1}
}

@article{Nelson1991,
  author={Daniel B. Nelson}, title={Conditional Heteroskedasticity in Asset Returns: A New Approach},
  journal={Econometrica}, volume={59}, number={2}, pages={347--370},
  year={1991}, doi={10.2307/2938260}
}

@article{ChristoffersenDiebold2006,
  author={Peter F. Christoffersen and Francis X. Diebold},
  title={Financial Asset Returns, Direction-of-Change Forecasting, and Volatility Dynamics},
  journal={Management Science}, volume={52}, number={8}, pages={1273--1287},
  year={2006}, doi={10.1287/mnsc.1060.0520}
}

@article{BlackScholes1973,
  author={Fischer Black and Myron Scholes},
  title={The Pricing of Options and Corporate Liabilities},
  journal={Journal of Political Economy}, volume={81}, number={3}, pages={637--654},
  year={1973}, doi={10.1086/260062}
}

@article{UhlenbeckOrnstein1930,
  author={George E. Uhlenbeck and Leonard S. Ornstein},
  title={On the Theory of the {Brownian} Motion},
  journal={Physical Review}, volume={36}, number={5}, pages={823--841},
  year={1930}, doi={10.1103/PhysRev.36.823}
}

@article{Vasicek1977,
  author={Oldrich Vasicek}, title={An Equilibrium Characterization of the Term Structure},
  journal={Journal of Financial Economics}, volume={5}, number={2}, pages={177--188},
  year={1977}, doi={10.1016/0304-405X(77)90016-2}
}

@article{Heston1993,
  author={Steven L. Heston},
  title={A Closed-Form Solution for Options with Stochastic Volatility with Applications to Bond and Currency Options},
  journal={Review of Financial Studies}, volume={6}, number={2}, pages={327--343},
  year={1993}, doi={10.1093/rfs/6.2.327}
}

@article{MandelbrotVanNess1968,
  author={Benoit B. Mandelbrot and John W. {Van Ness}},
  title={Fractional {Brownian} Motions, Fractional Noises and Applications},
  journal={SIAM Review}, volume={10}, number={4}, pages={422--437},
  year={1968}, doi={10.1137/1010093}
}

@article{Hou2017,
 author={Hou, Yunfei and Liu, Feiyan and Gao, Jianbo and Cheng, Changxiu and Song, Changqing}, title={Characterizing Complexity Changes in {Chinese} Stock Markets by Permutation Entropy}, journal={Entropy}, year={2017}, volume={19}, number={10}, pages={514}, doi={10.3390/e19100514}}

@article{OlbrysOstrowski2021,
 author={Olbr{\'y}s, Joanna and Ostrowski, Krzysztof}, title={An Entropy-Based Approach to Measurement of Stock Market Depth}, journal={Entropy}, year={2021}, volume={23}, number={5}, pages={568}, doi={10.3390/e23050568}}

@article{Zwydak2026,
 author={Zwydak, Jakub and W\k{a}torek, Marcin and Kwapie{\'n}, Jaros{\l}aw and Dro{\.z}d{\.z}, Stanis{\l}aw}, title={Detecting Unusual Trading Patterns on Cryptocurrency Exchanges by Means of Complexity Measures}, journal={Entropy}, year={2026}, volume={28}, number={7}, pages={804}, doi={10.3390/e28070804}}

@article{Campbell1998econometrics,
  title={The econometrics of financial markets},
  author={Campbell, John Y and Lo, Andrew W and MacKinlay, A Craig and Whitelaw, Robert F},
  journal={Macroeconomic Dynamics},
  volume={2},
  number={4},
  pages={559--562},
  year={1998},
  publisher={Cambridge University Press}
}

@inproceedings{Renyi1961measures,
  title={On measures of entropy and information},
  author={R{\'e}nyi, Alfr{\'e}d},
  booktitle={Proceedings of the fourth Berkeley symposium on mathematical statistics and probability, volume 1: contributions to the theory of statistics},
  volume={4},
  pages={547--562},
  year={1961},
  organization={University of California Press}
}

@article{dragulescu2000statistical,
  author  = {Dr{\u{a}}gulescu, Adrian and Yakovenko, Victor M.},
  title   = {Statistical mechanics of money},
  journal = {The European Physical Journal B},
  year    = {2000},
  volume  = {17},
  number  = {4},
  pages   = {723--729},
  doi     = {10.1007/s100510070114}
}

@article{bouchaud1998langevin,
  author  = {Bouchaud, Jean-Philippe and Cont, Rama},
  title   = {A {Langevin} approach to stock market fluctuations and crashes},
  journal = {The European Physical Journal B},
  year    = {1998},
  volume  = {6},
  number  = {4},
  pages   = {543--550},
  doi     = {10.1007/s100510050582}
}

@article{watanabe2009random,
  author  = {Watanabe, Kota and Takayasu, Hideki and Takayasu, Misako},
  title   = {Random walker in temporally deforming higher-order potential forces observed in a financial crisis},
  journal = {Physical Review E},
  year    = {2009},
  volume  = {80},
  number  = {5},
  pages   = {056110},
  doi     = {10.1103/PhysRevE.80.056110}
}

@article{DodisORS2008,
  author  = {Dodis, Yevgeniy and Ostrovsky, Rafail and Reyzin, Leonid and Smith, Adam},
  title   = {Fuzzy extractors: How to generate strong keys from biometrics and other noisy data},
  journal = {SIAM Journal on Computing},
  volume  = {38},
  number  = {1},
  pages   = {97--139},
  year    = {2008}
}



\end{adjustwidth}
\end{document}